\documentclass[11pt]{article}

\usepackage{tikz}
\usepackage[margin=2cm]{geometry}
\usepackage{float}
\usepackage{amsmath,amssymb,amsthm}
\usepackage{mathtools}
\usepackage{fullpage}
\usepackage[hidelinks]{hyperref}
\usepackage{enumitem}
\usepackage{latexstyle}
\usepackage[most]{tcolorbox}
\newcommand{\TMI}{\mathsf{Test}\text{-}\mathsf{max}\text{-}\mathsf{influence}}
\newcommand{\flo}{f_{\mathrm{lo}}}
\newcommand{\fhi}{f_{\mathrm{hi}}}

\newtheorem{theorem}{Theorem}[section]
\newtheorem{corollary}[theorem]{Corollary}
\newtheorem{lemma}[theorem]{Lemma}
\newtheorem{claim}[theorem]{Claim}

\theoremstyle{definition}
\newtheorem{definition}[theorem]{Definition}

\theoremstyle{remark}
\newtheorem{remark}[theorem]{Remark}

\newcommand{\MaxInf}{\operatorname{MaxInf}}
\newcommand{\Prb}{\mathbf{Pr}}
\newcommand{\Unif}{\operatorname{Unif}}
\newcommand{\HI}{\mathsf{HI}}
\newcommand{\LO}{\mathsf{LO}}
\newcommand{\BAD}{\mathsf{BAD}}
\newcommand{\sfk}{\mathsf{k}}

\newcommand{\bit}{\{0,1\}}
\newcommand{\pmbit}{\{-1,1\}}
\renewcommand{\Phi}{\varphi}

\newcommand{\Dlo}{\mathcal{D}_{\mathrm{lo}}}
\newcommand{\Dhi}{\mathcal{D}_{\mathrm{hi}}}

\newcommand{\Dict}{\mathrm{Dict}}

\newcommand{\EMI}{\mathsf{EstMaxInf}}
\newcommand{\CCO}{\mathsf{CCO}}

\title{Testing and Estimating the Maximum Influence\\ of Boolean Functions}

\author{
  Yiqiao Bao\\
  University of Pennsylvania\\
  \texttt{shirleyy.bao@gmail.com}
  \and
  Anindya De\\
  University of Pennsylvania\\
  \texttt{anindyad@engineering.upenn.edu}
  \and
  Sampath Kannan\\
  University of Pennsylvania\\
  \texttt{kannan@engineering.upenn.edu}
}

\date{}

\begin{document}

\maketitle

\begin{abstract}

The influence of a variable is a fundamental concept in the analysis of Boolean functions. Here we study the problem of deciding if the maximum influence is high. We prove that, for every $k$ up to $O(n/\log n)$, distinguishing functions having a variable of influence at least $1-1/k$ from functions in which every variable has influence at most $1/k$ requires $\Omega(n/k)$ queries, even for adaptive algorithms; the range of $k$ is optimal up to a constant factor. We then give a matching testing algorithm that, for every threshold $\eta$, distinguishes $\MaxInf(f)\ge \eta$ from $\MaxInf(f)\le \eta/k$ using $O(n/(k\eta))$ queries. Thus, for constant $\eta<1$, the lower bound is tight up to constant factors. Finally, for Boolean functions of total influence at most $s$, we give a polynomial-query algorithm that estimates the maximum influence to additive error $\delta$ using $\operatorname{poly}(s,1/\delta)$ queries.

Our lower bound is based on a novel lazy-sampling construction whose transcript-generation process is independent of the hidden influential coordinate. Our estimation algorithm for the case of low total influence uses the coordinate-oracle framework of De, Mossel, and Neeman to recover highly influential coordinates from low-degree structure.

\end{abstract}

\section{Introduction}\label{sec:intro}

For a Boolean function $f\colon\pmbit^n\to\pmbit$ and a coordinate $i\in[n]$, the
\emph{influence} $\Inf_i(f)$ of $i$ is the probability that flipping the $i$-th coordinate of a
uniformly random input changes the value of $f$. If $f$ aggregates the binary votes of $n$
voters, then $\Inf_i(f)$ is the probability that voter $i$ is pivotal, that is, that the outcome
depends on the vote of $i$. Influences were brought into theoretical computer science by Ben-Or
and Linial~\cite{BL85} in their study of collective coin flipping, and have since become one of
the central notions in the analysis of Boolean functions, with applications to sharp threshold
phenomena, noise sensitivity, learning theory, and property testing. In this paper we study the
\emph{maximum influence}
\[
\MaxInf(f)=\max_{i\in[n]}\Inf_i(f),
\]
which is perhaps the simplest measure of whether a Boolean function has a single decisive
variable.

We ask how many queries to $f$ are needed to determine whether $\MaxInf(f)$ is large. A single
influence $\Inf_i(f)$ can be estimated to within additive error $\delta$ with $O(1/\delta^2)$
queries, by sampling pairs $(x,x^{\oplus i})$. Estimating every influence in this way, with a
union bound over the $n$ coordinates, estimates $\MaxInf(f)$ with $O(n\log n/\delta^2)$
queries. The question is whether this dependence on $n$ is necessary.

\paragraph{Testing without dependence on the input size.}
Property testing~\cite{BLR93,RS96,GGR98} asks which properties of a large object can be
decided by an algorithm that inspects only a small part of it. A central
theme of the area is which properties can be tested with a number of queries that does not depend
on the input size $n$ at all. For Boolean functions, linearity can be tested with $O(1/\eps)$
queries~\cite{BLR93}, and the property of being a $k$-junta can be tested with a number of
queries that depends only on $k$ and $\eps$~\cite{FKRSS04}. 

We study the maximum influence through this lens. For a threshold $\eta\in(0,1]$ and a gap
parameter $k>1$, we consider the problem of distinguishing
\[
\MaxInf(f)\ge\eta\qquad\text{from}\qquad\MaxInf(f)\le\eta/k,
\]
with success probability at least $2/3$, given query access to $f$. We ask two questions.
\begin{enumerate}
\item For general Boolean functions, how must the query complexity of this problem grow with $n$?
\item Under which natural structural assumptions does the dependence on $n$ disappear, so that
$\MaxInf(f)$ can even be \emph{estimated} with a number of queries independent of $n$?
\end{enumerate}

\subsection{Our Results}\label{subsec:results}

Our first result shows that, without further assumptions, a linear dependence on $n$ is
unavoidable, even for adaptive algorithms and even when the gap between the two cases is as
large as possible.

\begin{theorem}[Lower bound]\label{thm:lower}
For every $2< k\le n/(32\log_2 n)$, every (possibly adaptive) randomized oracle algorithm that
distinguishes
\[
\MaxInf(f)\ge 1-1/k
\qquad\text{from}\qquad
\MaxInf(f)\le 1/k
\]
with success probability at least $2/3$ must make $\Omega(n/k)$ oracle queries.
\end{theorem}

The range of $k$ in Theorem~\ref{thm:lower} is optimal up to a constant factor. By the theorem
of Kahn, Kalai, and Linial~\cite{KKL88}, every function whose maximum influence is at most
$1/k\le\log n/(Cn)$, for a suitable constant $C$, is close to a constant function, and such
functions can be told apart from functions of maximum influence at least $1-1/k$ with $O(1)$
queries (Remark~\ref{rem:range}).

Our second result shows that the lower bound is tight.

\begin{theorem}[Upper bound]\label{thm:upper}
For every $\eta\in(0,1]$ and every integer $16\le k\le n$, there is an adaptive randomized
algorithm that, with success probability at least $2/3$, distinguishes
\[
\MaxInf(f)\ge\eta
\qquad\text{from}\qquad
\MaxInf(f)\le \eta/k
\]
using $O(n/(k\eta))$ oracle queries.
\end{theorem}

For constant $\eta<1$, Theorems~\ref{thm:lower} and~\ref{thm:upper} match up to constant factors.
In particular, for $k\ge 32$, applying Theorem~\ref{thm:upper} with $\eta=1/2$ and with
$\lfloor k/2\rfloor$ in place of $k$ solves the problem of Theorem~\ref{thm:lower} with $O(n/k)$
queries.

Our third result shows that the dependence on $n$ disappears entirely when the total influence
$\Inf(f)=\sum_{i\in[n]}\Inf_i(f)$ is bounded. In this case $\MaxInf(f)$ can even be
estimated, not just tested.

\begin{theorem}[Estimation under bounded total influence]\label{thm:est-intro}
For every $s\ge1$ and $\delta\in(0,1]$, there is an algorithm that, given query access to a
function $f\colon\pmbit^n\to\pmbit$ with $\Inf(f)\le s$, makes $\poly(s,1/\delta)$ queries to
$f$ and, with probability at least $7/10$, outputs an estimate $\widehat{M}$ satisfying
\[
\bigl|\widehat{M}-\MaxInf(f)\bigr|\le\delta .
\]
\end{theorem}

The query complexity in Theorem~\ref{thm:est-intro} does not depend on $n$. Together with Theorem~\ref{thm:lower}, it shows that the hard instances of the lower bound must have large total influence: if every function in some family of hard instances had total influence at most $s$, then, for $k\ge3$, Theorem~\ref{thm:est-intro} with $\delta=1/8$ would solve the problem of Theorem~\ref{thm:lower} with $\poly(s)$ queries, so $s$ must grow polynomially with $n/k$. The two results thus fit the theme above. A coordinate of influence close to $1$ can be hidden among many coordinates of small influence, and an algorithm learns nothing about it until its queries reach it. When the total influence is bounded, however, every highly influential coordinate carries most of its influence on low-degree Fourier coefficients, where it can be found with a number of queries
independent of $n$.

\subsection{Our Techniques}\label{subsec:techniques}

\paragraph{The lower bound.} By Yao's principle~\cite{Yao77}, it suffices to construct two
distributions over functions, one supported on functions with a coordinate of influence at least
$1-1/k$ and one on functions all of whose influences are at most $1/k$, that no deterministic
algorithm making $o(n/k)$ queries can distinguish. Our hard functions have the form $\flo=g$ and
$\fhi=x_c\oplus g$ for a random function $g$ and a uniformly random \emph{hidden coordinate}
$c\in[n]$. If $g$ were a uniformly random function, the two distributions would be hard to
distinguish, but every coordinate of $\flo=g$ would have influence about $1/2$. To make all
influences of $g$ small, we partition the cube $\bit^n$ into $K=\Theta(k)$ \emph{groups}, assign
every coordinate to a uniformly random group, and let $g$ be, on each group, a uniformly random
function of only the coordinates assigned to that group. Coordinate $i$ then influences $g$ only
when $x$ lies in the group of $i$, or when flipping $x_i$ moves $x$ to another group. Hence all
influences of $g$ are small provided that the partition is \emph{balanced} (every group has
measure at most $1/K$) and has \emph{small boundaries} (flipping any single coordinate changes the
group with probability at most $1/K$). We give a simple partition with both properties, the
\emph{priority partition}, whenever $n\ge 8K\log_2(2K)$; this condition is what limits the range
of $k$ in Theorem~\ref{thm:lower}. The coordinates are split into $4K$ blocks, each consisting of
a few \emph{priority bits} and a few \emph{label bits}; the block with the largest priority is the
leader, and the group of $x$ is the label of the leader.

To show that the two distributions are indistinguishable, we simulate the answers to the queries
of the algorithm by a \emph{lazy-sampling procedure} that reveals the random assignment of
coordinates to groups only when it is needed, and only one coordinate at a time. The procedure
does not depend on the hidden coordinate $c$. The two distributions produce the same transcript
unless $c$ is one of the \emph{touched} coordinates whose group the procedure has revealed, and
each query touches at most $K$ coordinates in expectation. Hence an algorithm making $M$ queries
succeeds with advantage at most $KM/n$, and so it must make $\Omega(n/K)=\Omega(n/k)$ queries.
This argument works for every partition, and shows in general that $n/(3K)$ queries are needed to
distinguish maximum influence at least $1-\eps$ from at most $\eps$, where $\eps$ is the sum of
the largest group measure and the largest boundary probability.

\paragraph{The upper bound.} Our algorithm partitions the coordinates into groups of size about
$k/16$ and tests each group $U$ by repeatedly drawing a uniformly random $x$, resampling the
coordinates of $U$ to obtain $y$, and checking whether $f(x)\neq f(y)$. The probability of this
event is at least half of the largest influence in $U$ and at most half of the total influence of
$U$. Thus a group containing a coordinate of influence at least $\eta$ produces disagreements at
rate at least $\eta/2$, whereas every group in the low-influence case produces them at rate at
most $\eta/32$. The algorithm treats the disagreements of each group as a sequential test: it
abandons a group as soon as the observed rate falls below a threshold, and it declares the
high-influence case once the total number of queries exceeds $O(n/(k\eta))$. The analysis
reduces to bounding the stopping time of a one-dimensional random walk: in the low-influence case
the walk has negative drift, so each group is abandoned after $O(1/\eta)$ queries in expectation
and the budget suffices for all $O(n/k)$ groups; in the high-influence case the walk of the group
containing the influential coordinate has positive drift and with constant probability never
stops.

\paragraph{Estimation under bounded total influence.} Our algorithm builds on the
\emph{coordinate oracles} of De, Mossel, and Neeman~\cite{DMN19}, which provide, with a number of
queries independent of $n$, query access to an approximate dictator $\pm x_i$ for every
coordinate $i$ of large \emph{low-degree} influence, without revealing $i$. We first observe that
bounded total influence forces every coordinate of large influence to retain most of its
influence on Fourier coefficients of low degree, so every coordinate that may attain the maximum
influence has an oracle. Given an oracle for $\pm x_i$, we then estimate $\Inf_i(f)$ without
knowing $i$: multiplying $f$ by $\pm x_i$ shifts its Fourier weight, and a damped version of
$\Inf_i(f)$ can be read off from the noise stabilities of $f$ and of $f\cdot(\pm x_i)$, both of
which can be estimated by sampling. The algorithm outputs the largest of these estimates.

\subsection{Related Work}\label{subsec:related}

\paragraph{Influence of variables.} Ben-Or and Linial~\cite{BL85} introduced the tribes
function, a nearly balanced function whose maximum influence is $O(\log n/n)$. Kahn, Kalai, and
Linial~\cite{KKL88} proved that this is optimal: every function $f$ with $\Prb(f=1)=p$ has a
variable of influence $\Omega(p(1-p)\log n/n)$. Bourgain, Kahn, Kalai, Katznelson, and
Linial~\cite{BKKKL92} extended this theorem to product spaces. Russo~\cite{Rus82} and
Talagrand~\cite{Tal94} showed that monotone functions with small maximum influence have sharp
thresholds, and Friedgut and Kalai~\cite{FK96} used the theorem of~\cite{BKKKL92} to show that
every monotone graph property has a sharp threshold. Friedgut~\cite{Fri98} showed that every
function with total influence at most $s$ is $\eps$-close to a junta on $2^{O(s/\eps)}$
variables, and O'Donnell, Saks, Schramm, and Servedio~\cite{OSSS05} showed that every balanced
function computed by a decision tree of depth $d$ has a variable of influence at least $1/d$.

\paragraph{Testing properties of Boolean functions.} Many properties of Boolean functions have
been studied in the testing framework, including linearity~\cite{BLR93}, dictators and
monomials~\cite{PRS02}, low-degree polynomials over $\F_2$~\cite{AKKLR05}, and
halfspaces~\cite{MORS10}. Diakonikolas et al.~\cite{DLMORSW07} showed that many classes of
functions with concise representations, including $s$-term DNF formulas, size-$s$ decision trees,
and $s$-sparse polynomials over finite fields, can be tested with $\poly(s/\eps)$ queries. Two
properties have received particular attention. For monotonicity~\cite{GGLRS02,CST14,KMS18,BB16,CWX17,CCCPS26},
the best known tester makes $\tilde{O}(\sqrt{n}/\eps^2)$ non-adaptive queries~\cite{KMS18}, and
every tester, even an adaptive one, must make a number of queries polynomial in
$n$~\cite{BB16,CWX17}. For being a $k$-junta~\cite{FKRSS04,B09,CSTWX18,CLSSX18,Bsh20,DMN19}, the
query complexity is independent of $n$: $k$-juntas can be tested with $\poly(k)/\eps$
queries~\cite{FKRSS04}, improved to $\tilde{O}(k/\eps)$ by Blais~\cite{B09}, and recent work has
extended junta testing to the distribution-free~\cite{CLSSX18,Bsh20} and tolerant~\cite{DMN19}
settings.

\paragraph{Estimating influences and other parameters.} Ron, Rubinfeld, Safra, Samorodnitsky,
and Weinstein~\cite{RRSSW12} showed that the total influence of a monotone function can be
approximated to within a factor of $1\pm\delta$ with $\tilde{O}(\sqrt{n}/\Inf(f))\cdot\poly(1/\delta)$
queries, which is nearly optimal, while for general functions $\Omega(n/\Inf(f))$ queries are
required. Ron and Tsur~\cite{RT11} studied approximating the number of relevant variables of a
function, and gave a tester that distinguishes functions with at most $k$ relevant variables from
functions far from having at most $(1+\gamma)k$ relevant variables with a number of queries
independent of $n$. Rubinfeld and Vasilyan~\cite{RV19} gave an algorithm that approximates the
noise sensitivity of a monotone function with a number of queries sublinear in $n$. Finally, De,
Mossel, and Neeman~\cite{DMN19} constructed the coordinate oracles that our estimation algorithm
uses. To our knowledge, the query complexity of testing or estimating $\MaxInf(f)$ itself has not
been studied before.

\subsection{Preliminaries}\label{subsec:prelim}
For $x\in\{0,1\}^n$, let $x^{\oplus i}$ be the string obtained from $x$ with coordinate $i$ flipped.

For $f:\{0,1\}^n\to\{0,1\}$ (or $f:\{-1,1\}^n\to\{-1,1\}$) and $i \in [n]$, the influence of coordinate $i$ is the encoding-independent quantity
\[
\Inf_i(f) = \Prb_{x\sim\Unif}
(f(x) \neq f(x^{\oplus i})).
\]
Under the Fourier expansion $f=\sum_S\hat{f}(S)\chi_S$ of a $\{-1, 1\}$-valued $f$
where $\chi_S(x) = \prod_{i\in S}x_i,$ one has $\Inf_i(f) = \sum_{S\ni i}\hat{f}(S)^2$ and the total influence $\Inf(f)=\sum_{i\in[n]}\Inf_i(f)=\sum_S|S|\hat{f}(S)^2$. The maximum influence is $\MaxInf(f) = \max_{i\in[n]}\Inf_i(f).$

For $U\subset[n]$ let
$y\sim N^{(U)}(x)$ be the string obtained from $x$ by resampling each coordinate in $U$ independently and uniformly while retaining the other coordinates,
and put $P_U := \Prb_{x\sim\Unif, y\sim N^{(U)}(x)}(f(x)\neq f(y))$.

\subsection{Organization}\label{subsec:organization}
Section~\ref{sec:lower} proves the lower bound,
Theorem~\ref{thm:lower}. Section~\ref{sec:upper} gives the matching upper bound,
Theorem~\ref{thm:upper}. Section~\ref{sec:upper-est} presents the estimation algorithm for
functions of bounded total influence and proves Theorem~\ref{thm:est-intro}.

\subsection{AI Methodology}\label{subsec:ai}
The main ideas and the primary part of this work are due to the authors. We used an AI assistant
(Claude, Anthropic) to check the proofs and the calculations. It suggested corrections and minor edits of the text. The authors have verified all of these
changes and take full responsibility for the content of the paper.

\section{Lower Bounds for Testing the Maximum Influence}\label{sec:lower}
In this section we prove Theorem~\ref{thm:lower}. As discussed in Section~\ref{subsec:results}, the bound is tight up to a constant factor, and so is the upper limit on $k$ (Remark~\ref{rem:range}). Throughout this section, $\log$ denotes the logarithm to base~$2$.

\subsection{Proof Overview}\label{subsec:lower-overview}

Throughout this section, $\Pr_x(\,\cdot\,)$ denotes probability over a uniformly random
$x\in\bit^n$.

\paragraph{Hard instances from a partition of the cube.}
Our hard functions are built on top of a partition of $\bit^n$ into $K$ \emph{groups}. (We write
$K$ for the number of groups to keep it apart from the parameter $k$ of
Theorem~\ref{thm:lower}; in the end we take $2k<K\le 4k$.) We
describe the partition by its \emph{group map} $G\colon\bit^n\to[K]$, so that the groups are
$\calG_\ell:=G^{-1}(\ell)$ for $\ell\in[K]$. The map $G$ is fixed in advance and known to the
algorithm. Given $G$, we assign every coordinate $i\in[n]$ to a uniformly random group
$\sigma(i)\in[K]$ and call $J_\ell:=\sigma^{-1}(\ell)$ the set of \emph{special coordinates} of
group $\ell$. The low-influence function $\flo=g$ is, on each group $\calG_\ell$, a uniformly
random function of the special coordinates of that group. The high-influence function is
$\fhi(x)=x_c\oplus g(x)$ for a uniformly random \emph{hidden coordinate} $c\in[n]$.

Flipping coordinate $i$ can change the value of $g$ only if $x$ lies in the one group for which
$i$ is special, or if the flip moves $x$ into a different group. Two parameters of the partition
therefore control the variable influences of $g$:
\begin{equation}\label{eq:mu-beta}
\mu(G):=\max_{\ell\in[K]}\ \Pr_x\bigl(G(x)=\ell\bigr)
\qquad\text{and}\qquad
\beta(G):=\max_{i\in[n]}\ \Pr_x\bigl(G(x)\neq G(x^{\oplus i})\bigr),
\end{equation}
the largest mass of a group, and the largest boundary between groups in a coordinate direction.
We show that $\MaxInf(\flo)\le\mu(G)+\beta(G)$ and $\MaxInf(\fhi)\ge 1-\mu(G)-\beta(G)$ for
every outcome of the random choices (Lemma~\ref{lem:hard-influences}).

\paragraph{Indistinguishability.}
An algorithm learns about $c$ only from two queries $q,q'$ that differ on $c$, lie
in the same group $\calG_\ell$, and agree on $J_\ell$. However, if $q,q'\in\calG_\ell$ differ on a
set $D$ of coordinates, then they agree on $J_\ell$ only if none of the coordinates in $D$ was
assigned to $J_\ell$, which happens with probability $(1-1/K)^{|D|}$. A pair of queries can thus
test only $O(K)$ candidates for the hidden coordinate, which suggests that $\Omega(n/K)$ queries
are necessary.

To make this precise we answer the queries by a \emph{lazy-sampling procedure}, which draws the
assignment $\sigma(i)$ of a coordinate only when the answer to a query depends on it. The
procedure never consults the hidden coordinate. The coordinates whose assignment the procedure has drawn
form a random set $T\subseteq[n]$ of \emph{touched} coordinates, and we couple the answers of
$\flo$ and $\fhi$ so that they coincide unless the event
\[
\BAD:=\{c\in T\}
\]
occurs. Since $T$ is independent of $c$, we have $\Pr(\BAD)=\E[|T|]/n$, and we show that every
query touches at most $K$ coordinates in expectation. This yields the following general
statement, which we prove in Section~\ref{subsec:indistinguishability}.

\begin{theorem}[Lower bound from a partition]\label{thm:partition-lb}
Let $G\colon\bit^n\to[K]$ be any map and let $\eps_G:=\mu(G)+\beta(G)$. Every randomized oracle
algorithm that distinguishes $\MaxInf(f)\ge 1-\eps_G$ from $\MaxInf(f)\le\eps_G$ with success
probability at least $2/3$ must make at least $n/(3K)$ oracle queries.
\end{theorem}

\paragraph{A balanced partition with small boundaries.}
Theorem~\ref{thm:partition-lb} reduces Theorem~\ref{thm:lower} to a combinatorial
question: partition the cube into $K$ groups so that $\mu(G)$ and $\beta(G)$ are both $O(1/K)$.
The first is a requirement on the balance of the partition, the second on its boundaries. In Section~\ref{subsec:priority-partition} we build a \emph{priority
partition}. The coordinates are divided into $4K$ blocks, each consisting of a \emph{priority}
string and a \emph{label} string. The block with the highest priority is the \emph{leader}, and
$G(x)$ is the label of the leader. Labels are independent of priorities, so every group has
mass exactly $1/K$. And flipping a coordinate can change the group only if its block is the
leader before or after the flip, which has probability $O(1/K)$ because each of the $4K$ blocks
leads with probability at most $1/(2K)$. We obtain $\mu(G)=1/K$ and $\beta(G)\le 1/K$ whenever
$n\ge 8K\log(2K)$ (Corollary~\ref{cor:priority-partition}).
Theorem~\ref{thm:lower} follows by applying Theorem~\ref{thm:partition-lb} to this
partition with a suitable number $2k<K\le 4k$ of groups.

\subsection{The Hard Distributions}\label{subsec:hard-distributions}

Fix a map $G:\bit^n\to[K]$ with groups $\calG_\ell=G^{-1}(\ell)$. For $x\in\bit^n$ and
$J\subseteq[n]$ we write $x|_J\in\bit^J$ for the restriction of $x$ to the coordinates in $J$.

\begin{definition}[The distributions $\Dlo$ and $\Dhi$]\label{def:hard-distributions}
Draw $\sigma\colon[n]\to[K]$ uniformly at random and let $J_\ell:=\sigma^{-1}(\ell)$ for
$\ell\in[K]$. Then draw, independently for every $\ell\in[K]$, a uniformly random function
$h_\ell\colon\bit^{J_\ell}\to\bit$, and define $g\colon\bit^n\to\bit$ by
\[
g(x):=h_\ell\bigl(x|_{J_\ell}\bigr)\qquad\text{where }\ell=G(x).
\]
Finally draw $c\in[n]$ uniformly at random, independently of $(\sigma,h_1,\dots,h_K)$. We let
$\Dlo$ be the distribution of $\flo:=g$, and $\Dhi$ the distribution of $\fhi$, where
$\fhi(x):=x_c\oplus g(x)$.
\end{definition}

We say that coordinate $i$ is \emph{special} in group $\sigma(i)$, and we call the pair
$\bigl(G(x),\,x|_{J_{G(x)}}\bigr)$ the \emph{key} of $x$. The value $g(x)$ depends only on the
key of $x$, and distinct keys receive independent uniformly random bits.

\begin{lemma}[Bounding influences with the group structure]\label{lem:hard-influences}
For every outcome of $\sigma$, $h_1,\dots,h_K$ and $c$:
\begin{enumerate}
\item $\Inf_i(g)\le\mu(G)+\beta(G)$ for every $i\in[n]$; in particular
$\MaxInf(\flo)\le\mu(G)+\beta(G)$.
\item $\Inf_c(\fhi)=1-\Inf_c(g)\ge 1-\mu(G)-\beta(G)$, and $\Inf_i(\fhi)=\Inf_i(g)$ for
every $i\neq c$.
\end{enumerate}
\end{lemma}

\begin{proof}
(1). Fix $i\in[n]$. Suppose that $G(x)=G(x^{\oplus i})=\ell$ for some $\ell\neq\sigma(i)$. Then
$i\notin J_\ell$, so $x$ and $x^{\oplus i}$ have the same key and $g(x)=g(x^{\oplus i})$.
Therefore $g(x)\neq g(x^{\oplus i})$ implies that $G(x)\neq G(x^{\oplus i})$ or
$G(x)=\sigma(i)$, and by a union bound
\[
\Inf_i(g)\le\Pr_x\bigl[G(x)\neq G(x^{\oplus i})\bigr]+\Pr_x\bigl[G(x)=\sigma(i)\bigr]
\le\beta(G)+\mu(G).
\]

(2). Since $x$ and $x^{\oplus c}$ differ on coordinate $c$, we have
$\fhi(x)\neq\fhi(x^{\oplus c})$ if and only if $g(x)=g(x^{\oplus c})$. Hence
$\Inf_c(\fhi)=1-\Inf_c(g)$, and the bound follows from (1). For $i\neq c$ the term $x_c$ is
unaffected by flipping coordinate $i$, so $\Inf_i(\fhi)=\Inf_i(g)$.
\end{proof}

Thus $\Dlo$ is supported on functions all of whose influences are at most $\mu(G)+\beta(G)$,
while every function in the support of $\Dhi$ has exactly one coordinate of influence at least
$1-\mu(G)-\beta(G)$ as soon as $\mu(G)+\beta(G)<1/2$.
\subsection{A Balanced Partition with Small Boundaries}\label{subsec:priority-partition}

We now construct a partition into $K$ groups for which both $\mu(G)$ and $\beta(G)$ are at most $1/K$.

\begin{definition}[Priority partition]\label{def:priority-partition}
Let $L\ge 0$, $w\ge 0$ and $s\ge 1$ be integers with $s(w+L)\le n$, and let $K=2^L$ and identify the group labels $[K]$ with the binary strings $\bit^L$. Divide the first $s(w+L)$ coordinates into $s$ consecutive \emph{blocks} of
$w+L$ coordinates each; the remaining coordinates are \emph{unused}. For $x\in\bit^n$ and a
block $b\in[s]$, the first $w$ bits of block $b$, read as an integer in binary, form the
\emph{priority} $P_b(x)\in\{0,1,\dots,2^w-1\}$ of the block, and its last $L$ bits form its
\emph{label} $\lambda_b(x)\in\bit^L$. The \emph{leader} $b^*(x)\in[s]$ is the block of largest
priority, where ties are broken in favour of the smallest index. The \emph{priority partition}
with parameters $(s,w,L)$ is the map
\[
G(x):=\lambda_{b^*(x)}(x)\in\bit^L\cong[K].
\]
\end{definition}

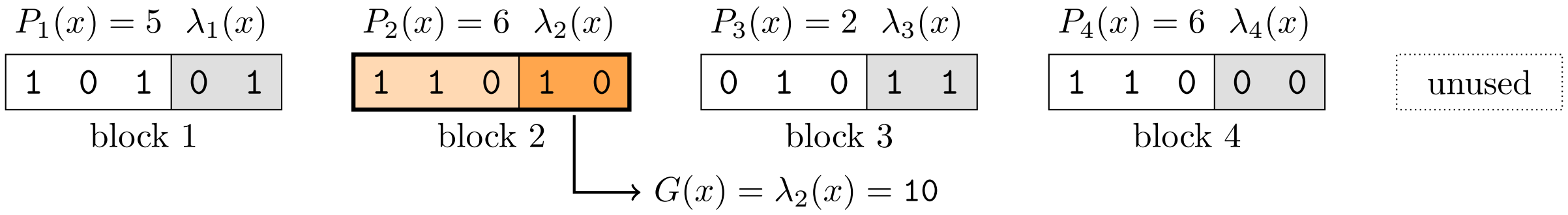
\begin{figure}[H]
\centering
\begin{tikzpicture}[x=0.56cm,y=0.56cm]
  \foreach \b/\bits/\val in {1/{1,0,1,0,1}/5, 2/{1,1,0,1,0}/6, 3/{0,1,0,1,1}/2, 4/{1,1,0,0,0}/6} {
    \begin{scope}[shift={({(\b-1)*6.3},0)}]
      \ifnum\b=2
        \fill[orange!30] (0,0) rectangle (3,1);
        \fill[orange!70] (3,0) rectangle (5,1);
      \else
        \fill[gray!25] (3,0) rectangle (5,1);
      \fi
      \draw (0,0) rectangle (5,1);
      \draw (3,0) -- (3,1);
      \foreach \v [count=\i] in \bits
        \node[font=\ttfamily, inner sep=0pt] at ({\i-0.5},0.5) {\v};
      \node[above, font=\small] at (1.5,1) {$P_{\b}(x)=\val$};
      \node[above, font=\small] at (4,1) {$\lambda_{\b}(x)$};
      \node[below, font=\small] at (2.5,0) {block \b};
    \end{scope}
  }
  \draw[densely dotted] (25.2,0) rectangle (28.2,1);
  \node[font=\small] at (26.7,0.5) {unused};
  \draw[very thick] (6.3,0) rectangle (11.3,1);
  \draw[->, thick] (10.3,-0.1) -- (10.3,-1.5) -- (11.5,-1.5);
  \node[right, font=\small] at (11.5,-1.5) {$G(x)=\lambda_2(x)=\texttt{10}$};
\end{tikzpicture}
\caption{The priority partition with $s=4$ blocks, $w=3$ priority bits and $L=2$ label bits per
block. Blocks $2$ and $4$ both have the largest priority; the tie is broken towards the smaller
index, so block $2$ is the leader and $G(x)$ is its label.}
\label{fig:priority-partition}
\end{figure}

For a map $G$ with range $[K]$ and a coordinate $i\in[n]$ we write
\[
\Inf_i(G):=\Pr_x\bigl[G(x)\neq G(x^{\oplus i})\bigr],
\]
so that $\beta(G)=\max_{i\in[n]}\Inf_i(G)$. We call a coordinate a \emph{priority coordinate} or a \emph{label coordinate} according to the field of its block that it belongs to.

\begin{lemma}[Properties of the priority partition]\label{lem:priority-partition}
Let $G$ be the priority partition with parameters $(s,w,L)$, let $K=2^L$, and put
$\pi:=\frac1s+\frac1{2^w}$. Then:
\begin{enumerate}
\item $\Pr_x(G(x)=\ell)=1/K$ for every $\ell\in[K]$; in particular $\mu(G)=1/K$.
\item $\Pr_x(b^*(x)=b)\le\pi$ for every block $b\in[s]$.
\item $\Inf_i(G)\le\pi$ for every label coordinate $i$, $\Inf_i(G)\le 2\pi$ for every
priority coordinate $i$, and $\Inf_i(G)=0$ for every unused coordinate $i$. In particular
\[
\beta(G)\le\frac2s+\frac{2}{2^w}.
\]
\end{enumerate}
\end{lemma}

\begin{proof}
(1) The leader $b^*(x)$ is a function of the priority coordinates of $x$, and these are
independent of the label coordinates. Conditioned on any values of the priority coordinates,
$G(x)$ is the label of a fixed block and is therefore uniformly distributed on $\bit^L$.

(2) Write $N=2^w$. The priorities $P_1(x),\dots,P_s(x)$ are independent and uniformly
distributed on $\{0,1,\dots,N-1\}$. If $b$ is the leader, then $P_{b'}(x)\le P_b(x)$ for all
$b'\neq b$. Hence
\[
\Pr_x(b^*(x)=b)\ \le\ \sum_{p=0}^{N-1}\frac1N\Bigl(\frac{p+1}{N}\Bigr)^{s-1}
=\ \frac1N+\frac1N\sum_{q=1}^{N-1}\Bigl(\frac qN\Bigr)^{s-1}
\ \le\ \frac1N+\int_0^1t^{s-1}\,dt\ =\ \frac1N+\frac1s,
\]
where the last inequality uses that $t\mapsto t^{s-1}$ is nondecreasing on $[0,1]$, so that
$\frac1N(q/N)^{s-1}\le\int_{q/N}^{(q+1)/N}t^{s-1}\,dt$ for every $q$.

(3) The map $G$ does not depend on the unused coordinates. Let $i$ be a label coordinate of
block $b$. Flipping $i$ changes neither the priorities nor the leader, and it changes the label
of block $b$ only. So $G(x)\neq G(x^{\oplus i})$ if and only if $b^*(x)=b$, and
$\Inf_i(G)\le\pi$ by (2).

Now let $i$ be a priority coordinate of block $b$; flipping $i$ changes $P_b$ and nothing else. Notice that $G(x)\neq G(x^{\oplus i})$ implies $b^*(x)=b$ or $b^*(x^{\oplus i})=b$. As $x^{\oplus i}$ is
uniformly distributed, (2) gives $\Inf_i(G)\le 2\pi$.
\end{proof}

\begin{corollary}\label{cor:priority-partition}
Suppose $K=2^L\ge 2$ and $n\ge 8K\log(2K)$. The priority partition $G$ with $s=4K$ blocks, $w=L+2$
priority bits and $L$ label bits per block has $K$ groups and satisfies
\[
\mu(G)=\frac1K\qquad\text{and}\qquad\beta(G)\le\frac1K.
\]
\end{corollary}
\begin{proof}
The construction uses $s(w+L)=4K(2L+2)=8K\log(2K)\le n$ coordinates, and
$\frac2s+\frac2{2^w}=\frac1{2K}+\frac1{2K}=\frac1K$. The claim follows from
Lemma~\ref{lem:priority-partition}.
\end{proof}
\subsection{The Lazy-Sampling Procedure}\label{sec:lazy-sampling-mechanism}

We return to an arbitrary map $G\colon\bit^n\to[K]$ and describe a procedure that answers
oracle queries on the fly. Instead of drawing $\sigma$ and the functions $h_\ell$ in advance,
the procedure draws the assignment $\sigma(i)$ of a coordinate only when some answer depends on
it, and it draws one fresh bit for every new key that it encounters. It maintains the following
state.

\begin{itemize}
\item A set $T\subseteq[n]$ of \emph{touched} coordinates, together with the value
$\sigma(i)\in[K]$ of every $i\in T$. Coordinates outside $T$ are \emph{untouched}. A coordinate
is touched at most once, and its assignment never changes afterwards.
\item A partition of the set of points queried so far into \emph{cells}. Every cell $\calC$ is
contained in a single group and carries a bit $g(\calC)$, which is the answer given to all of
its members.
\end{itemize}
Initially $T=\emptyset$ and there are no cells.

\begin{framed}
\noindent\textbf{Lazy-sampling procedure.} When a point $q\in\bit^n$ is queried:
\begin{enumerate}
\item Let $\ell=G(q)$, and let $J=\{i\in T:\sigma(i)=\ell\}$ be the set of special coordinates
of group $\ell$ that have been revealed so far.

\item \emph{(No matching cell.)} If there is no cell $\calC\subseteq\calG_\ell$ all of whose
members agree with $q$ on $J$, create the new cell $\{q\}$, draw its bit $g(\{q\})$ uniformly
at random, and return this bit.

\item \emph{(Matching cell.)} Otherwise, let $\calC\subseteq\calG_\ell$ be the cell whose
members agree with $q$ on $J$ (it is unique by Lemma~\ref{lem:invariant}), let $r$ be any
member of $\calC$, and let
\[
\calI:=\{\,i\in[n]\setminus T:\ q_i\neq r_i\,\}
\]
be the set of untouched coordinates on which $q$ and $r$ differ. \emph{Examine} the coordinates
of $\calI$ one at a time, in increasing order; to examine a coordinate $i$, draw
$\sigma(i)\in[K]$ uniformly at random and add $i$ to $T$.
\begin{enumerate}
\item If an examined coordinate $i$ receives $\sigma(i)=\ell$, stop the examination
immediately, so that the remaining coordinates of $\calI$ stay untouched. Create the new cell
$\{q\}$, draw its bit $g(\{q\})$ uniformly at random, and return this bit.
\item If all coordinates of $\calI$ have been examined and none of them was assigned to $\ell$
(in particular, if $\calI=\emptyset$), add $q$ to $\calC$ and return $g(\calC)$.
\end{enumerate}
\end{enumerate}
\end{framed}

In the \emph{low-influence process}, a query $q$ is answered by the bit $a$ that the procedure
returns. In the \emph{high-influence process}, a hidden coordinate $c\in[n]$ is drawn uniformly
at random at the beginning, and the query $q$ is answered by $q_c\oplus a$. The procedure itself
never consults $c$: the hidden coordinate is used only to modify the answers. A point that is
queried a second time is sent back to its own cell by Step~3(b) and receives the same answer as
before. Figures~\ref{fig:initial}, \ref{fig:join} and~\ref{fig:split} illustrate Step~3.

\usetikzlibrary{calc}

\colorlet{orangeC}{orange!60}
\colorlet{purpleC}{violet!25}
\colorlet{grayC}{gray!30}

\def\cw{0.32}   
\def\rh{0.42}   

\def\colcolors{%
  none,grayC,grayC,grayC,grayC,grayC,none,none,none,orangeC,grayC,orangeC,orangeC,grayC,grayC,orangeC,none,grayC,none,grayC,grayC,none,none,none,none,none,none,grayC,none,purpleC,none,none,none,purpleC,none,purpleC,none,purpleC,purpleC,none}
\def\query{0,0,0,0,1,0,1,1,0,0,1,1,0,1,1,0,0,1,1,1,0,1,0,0,1,0,1,1,0,0,1,0,0,1,1,0,0,1,0,1}
\def\matrixrows{%
  {0,1,1,0,0,1,1,1,0,0,1,1,0,1,0,0,0,1,1,1,0,1,0,0,1,0,1,0,0,1,1,0,0,0,1,1,0,0,1,1},%
  {0,1,0,0,1,1,1,1,0,0,0,1,0,1,1,0,0,0,1,1,0,1,0,0,1,0,1,0,0,1,1,0,0,0,1,1,0,0,1,1},%
  {0,0,0,0,1,0,1,1,0,0,0,1,0,0,0,0,0,1,1,0,1,1,0,0,1,0,1,0,0,1,1,0,0,0,1,1,0,0,1,1},%
  {0,0,0,1,0,0,1,1,0,0,0,1,0,0,1,0,0,0,1,0,1,1,0,0,1,0,1,1,0,1,1,0,0,0,1,1,0,0,1,1},%
  {0,1,1,1,1,1,1,1,0,0,1,1,0,0,0,0,0,0,1,0,1,1,0,0,1,0,1,1,0,1,1,0,0,0,1,1,0,0,1,1},%
  {0,1,0,1,0,0,1,1,0,0,0,1,0,0,0,0,0,0,1,0,0,1,0,0,1,0,1,1,0,1,1,0,0,0,1,1,0,0,1,1},%
  {0,1,1,1,0,0,1,1,0,0,0,1,0,0,1,0,0,0,1,1,0,1,0,0,1,0,1,0,0,1,1,0,0,0,1,1,0,0,1,1},%
  {0,0,1,0,0,1,1,1,0,0,0,1,0,0,0,0,0,1,1,0,0,1,0,0,1,0,1,0,0,1,1,0,0,0,1,1,0,0,1,1},%
  {0,1,0,0,0,1,1,1,0,0,0,1,0,1,0,0,0,0,1,1,0,1,0,0,1,0,1,0,0,1,1,0,0,0,1,1,0,0,1,1},%
  {0,1,0,1,0,0,1,1,0,0,1,1,0,1,0,0,0,1,1,0,1,1,0,0,1,0,1,1,0,1,1,0,0,0,1,1,0,0,1,1}}

\newcommand{\drawpart}[3]{%
  \ifnum#3=1 \colorlet{purpleC}{grayC}\fi
  \foreach \c [count=\i] in \colcolors {
    \path[fill=\c] ({(\i-1)*\cw},{0.5*\rh}) rectangle ({\i*\cw},{-(#2+9.5)*\rh});
  }
  \foreach \b [count=\i] in \query
    \node[font=\ttfamily\small, inner sep=0pt] at ({(\i-0.5)*\cw},0) {\b};
  \node[left, font=\small] at (-0.4,0) {new query};
  \foreach \row [count=\r] in \matrixrows {
    \foreach \b [count=\i] in \row
      \node[font=\ttfamily\small, inner sep=0pt] at ({(\i-0.5)*\cw},{-(#2+\r-1)*\rh}) {\b};
  }
  \coordinate (#1-qNW) at (-0.15,{0.5*\rh+0.1});
  \coordinate (#1-qSE) at ({40*\cw+0.15},{-0.5*\rh-0.1});
  \coordinate (#1-mNW) at (-0.15,{-(#2-0.5)*\rh+0.1});
  \coordinate (#1-mSE) at ({40*\cw+0.15},{-(#2+9.5)*\rh-0.1});
}

\tikzset{bubble/.style={draw, densely dotted, thick, rounded corners=10pt}}

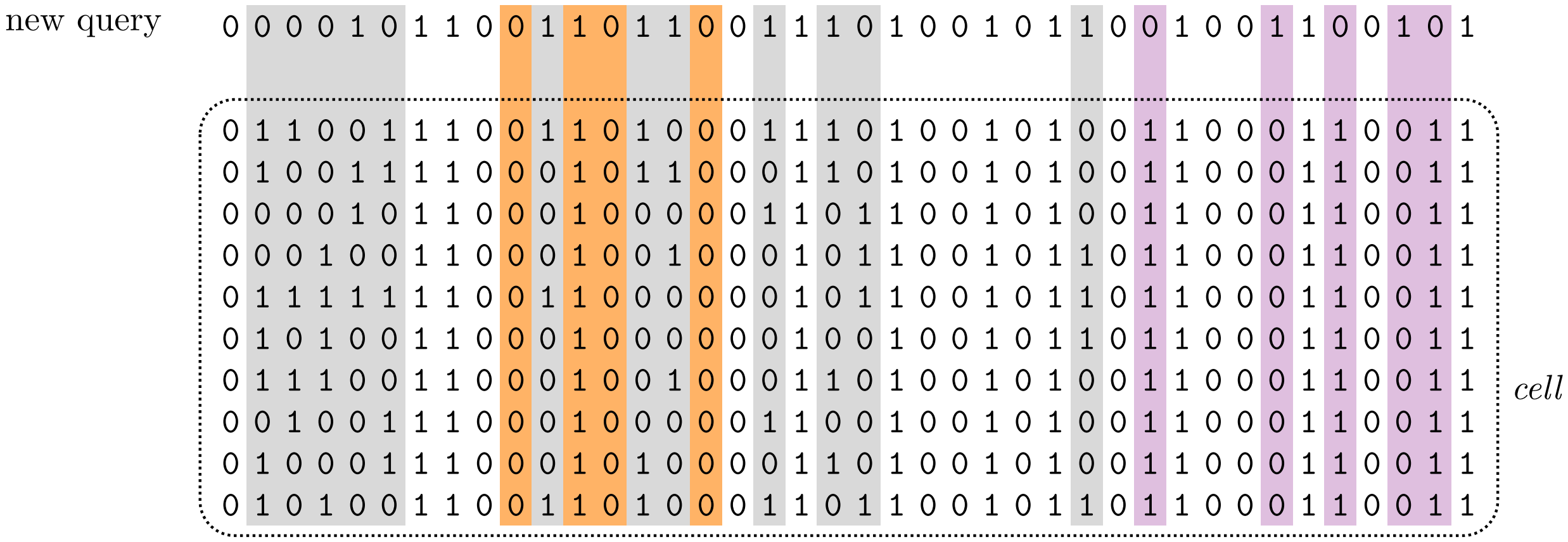
\begin{figure}[tp]
\centering
\resizebox{\linewidth}{!}{%
\begin{tikzpicture}
  \drawpart{A}{2.5}{0}
  \draw[bubble] (A-mNW) rectangle (A-mSE);
  \node[right, font=\small\itshape] at ($(A-mSE)+(0,1.5)$) {cell};
\end{tikzpicture}}
\caption{Step~3 of the lazy-sampling procedure. A new query $q$ (top row) lies in group $\calG_\ell$. The orange coordinates are the touched coordinates assigned to $\ell$, that is, the special coordinates $J$ of $\calG_\ell$ revealed so far; the gray coordinates are the touched coordinates assigned to other groups; all other coordinates are untouched. The dotted box is the \textit{cell} of $\calG_\ell$ whose members agree with $q$ on the orange coordinates; its members agree with each other on every coordinate that is not gray. The purple coordinates are the untouched coordinates on which $q$ differs from the \textit{cell}. They are examined one at a time, and $q$ either joins the \textit{cell} (Figure~\ref{fig:join}) or starts a new cell (Figure~\ref{fig:split}).}
\label{fig:initial}
\end{figure}

\begin{figure}[tp]
\centering
\resizebox{\linewidth}{!}{%
\begin{tikzpicture}
  \drawpart{B}{1.3}{1}
  \draw[bubble] ($(B-qNW)+(-0.1,0.1)$) rectangle (B-mSE);
  \node[right, font=\small\itshape] at ($(B-mSE)+(0,1.5)$) {cell};
\end{tikzpicture}}
\caption{Step~3(b). Every purple coordinate is examined and assigned to a group other than $\ell$, which happens with probability $1-1/K$ for each coordinate independently. All of them are now touched (gray), and $q$ joins the \textit{cell}.}
\label{fig:join}
\end{figure}
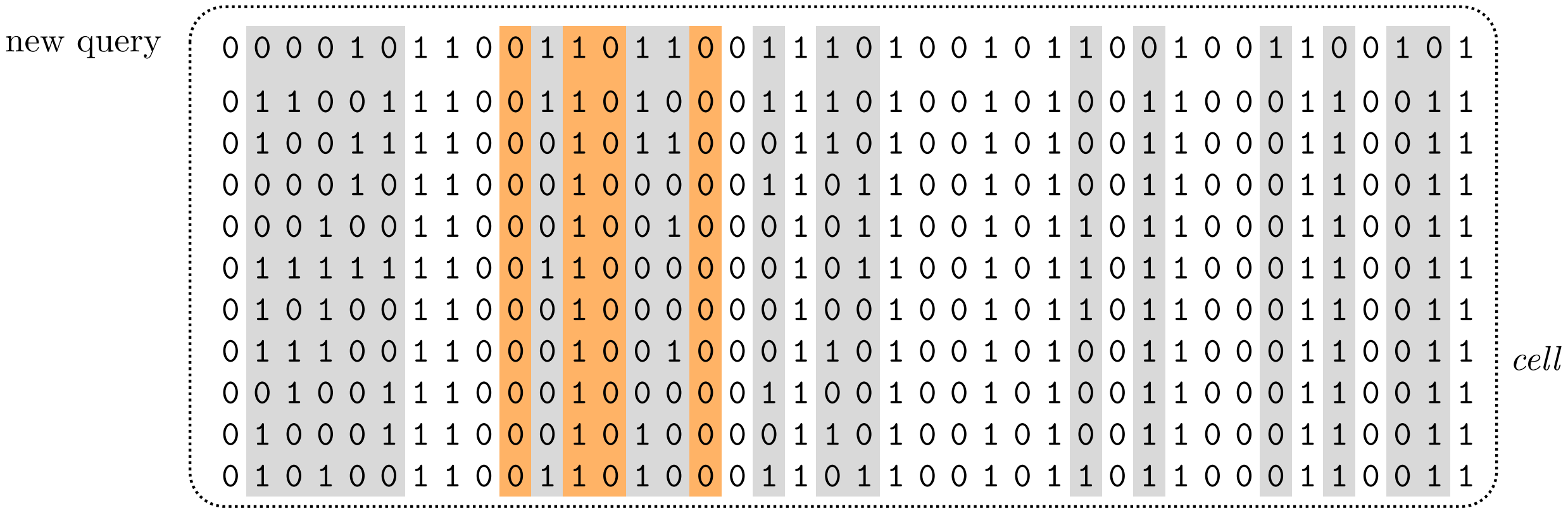

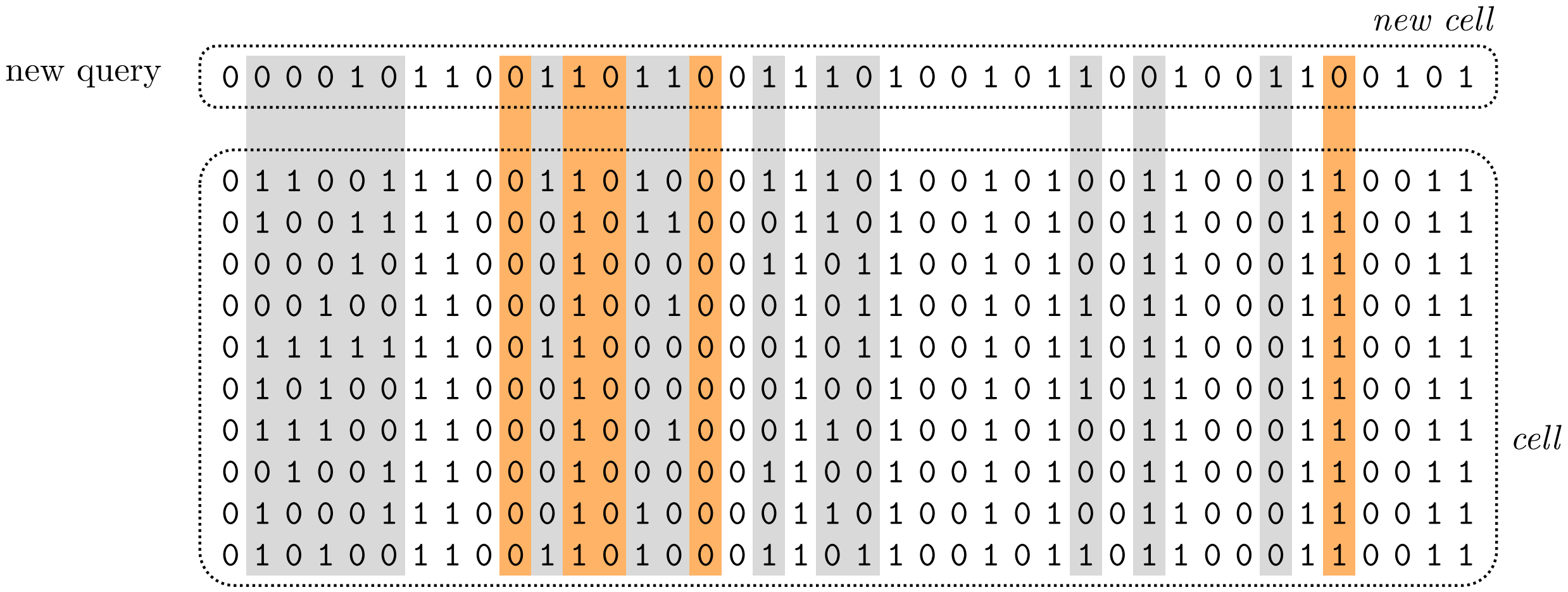
\begin{figure}[tp]
\centering
\resizebox{\linewidth}{!}{%
\begin{tikzpicture}
  \def\colcolors{%
    none,grayC,grayC,grayC,grayC,grayC,none,none,none,orangeC,grayC,orangeC,orangeC,grayC,grayC,orangeC,none,grayC,none,grayC,grayC,none,none,none,none,none,none,grayC,none,grayC,none,none,none,grayC,none,orangeC,none,none,none,none}
  \drawpart{C}{2.5}{0}
  \draw[bubble] (C-mNW) rectangle (C-mSE);
  \draw[bubble, rounded corners=5pt] (C-qNW) rectangle (C-qSE);
  \node[right, font=\small\itshape] at ($(C-mSE)+(0,1.5)$) {cell};
  \node[right, font=\small\itshape] at ($(C-qSE)+(-1.4,0.9)$) {new cell};
\end{tikzpicture}}
\caption{Step~3(a). The first two purple coordinates are assigned to other groups (gray), and the third one is assigned to $\ell$ (orange). The examination stops, the remaining two purple coordinates stay untouched, and $q$ starts a new cell.}
\label{fig:split}
\end{figure}

The procedure is governed by two invariants. We say that a coordinate is \emph{assigned to
$\ell$} if it is touched and $\sigma(i)=\ell$.

\begin{lemma}[Invariants]\label{lem:invariant}
At every time during the execution of the lazy-sampling procedure, and for every group
$\ell\in[K]$:
\begin{enumerate}
\item[(I1)] any two points in the same cell $\calC\subseteq\calG_\ell$ agree on every coordinate
that is untouched or assigned to $\ell$;
\item[(I2)] for any two distinct cells $\calC,\calC'\subseteq\calG_\ell$ there is a coordinate
$i$ assigned to $\ell$ such that $q_i\neq q'_i$ for all $q\in\calC$ and all $q'\in\calC'$.
\end{enumerate}
Consequently, the cell $\calC$ in Step~3 is unique, and the set $\calI$ does not depend on the
choice of $r$.
\end{lemma}

\begin{proof}
Both properties hold trivially at the beginning. We show that they are preserved by each of the
three kinds of changes to the state.

\emph{A coordinate $i$ is examined.} For every cell, the set of coordinates on which (I1)
requires agreement can only shrink: it loses $i$, unless $i$ is assigned to the group of the
cell. So (I1) is preserved. Property (I2) is preserved because a touched coordinate stays
touched and keeps its assignment.

\emph{A new cell $\{q\}$ is created.} Property (I1) is trivial for a single point. For (I2),
let $\calC'\subseteq\calG_\ell$ be another cell of the group of $q$. If $\{q\}$ was created in
Step~2, then some member of $\calC'$ differs from $q$ on some coordinate $i\in J$; by (I1) all
members of $\calC'$ agree on $i$, so all of them differ from $q$ on $i$. Suppose now that
$\{q\}$ was created in Step~3(a), after the examination of a coordinate $i$ with
$\sigma(i)=\ell$. If $\calC'=\calC$, then, since $i$ was untouched before, (I1) shows that all
members of $\calC$ agree with $r$ on $i$, and hence differ from $q$ on $i$. If
$\calC'\neq\calC$, then by (I2) there is a coordinate $i'\in J$ on which the members of $\calC'$
differ from those of $\calC$; as $q$ agrees with the members of $\calC$ on $J$, it differs from
the members of $\calC'$ on $i'$.

\emph{A point $q$ joins a cell $\calC$ in Step~3(b).} At this time every coordinate of $\calI$
is touched and assigned to a group other than $\ell$, so the set of coordinates assigned to
$\ell$ is still $J$. The point $q$ agrees with $r$ on $J$ by the choice of $\calC$, and it
agrees with $r$ on every untouched coordinate, because every previously untouched coordinate on
which they differ belonged to $\calI$. Since the other members of $\calC$ agree with $r$ on all
these coordinates by (I1), property (I1) holds for $\calC\cup\{q\}$. Property (I2) is preserved
because $q$ agrees with $r$ on $J$.

Finally, two distinct cells contained in $\calG_\ell$ whose members all agree with $q$ on $J$
would violate (I2), and by (I1) all members of $\calC$ agree on the untouched coordinates, so
$\calI$ is the same for every choice of $r$.
\end{proof}

The invariants say that the cells record exactly which of the queried points have the same key.
Indeed, extend the assignments revealed so far to an arbitrary map $\sigma\colon[n]\to[K]$.
Every coordinate of $J_\ell=\sigma^{-1}(\ell)$ is then either untouched or assigned to $\ell$.
So by (I1) any two points in the same cell have the same key, and by (I2) any two points in
different cells have different keys.

Next we show that the two processes sample exactly from the hard distributions. The
\emph{transcript} of a deterministic algorithm $\calA$ is the sequence of answers that it
receives; it determines all queries of $\calA$ and its output.

\begin{lemma}\label{lem:lazy-exact}
Let $\calA$ be a deterministic algorithm. The transcript of $\calA$ has the same distribution
when its queries are answered by the low-influence process as when they are answered by a
function $\flo\sim\Dlo$. Likewise, it has the same distribution when its queries are answered
by the high-influence process as when they are answered by a function $\fhi\sim\Dhi$.
\end{lemma}

\begin{proof}
We begin with the low-influence process. Draw $\sigma$ and $h_1,\dots,h_K$ as in
Definition~\ref{def:hard-distributions}, and let $\calA$ interact with the following
\emph{revealing} variant of the procedure, in which nothing is drawn: when a coordinate $i$ is
examined, the variant reads off the value $\sigma(i)$, and when a cell $\{q\}$ is created, its
bit is set to $g(q)$. Lemma~\ref{lem:invariant} also holds for the revealing variant, since its
proof does not depend on how the assignments and the bits are chosen.

\emph{The revealing variant answers every query $q$ with $g(q)$.} This is clear if $q$ starts a
new cell. If $q$ joins a cell $\calC$ that was created by a point $q'$, then $g(\calC)=g(q')$,
and $q$ and $q'$ have the same key because they lie in the same cell. Hence $g(q)=g(q')$.

\emph{The revealing variant and the lazy-sampling procedure generate the same distribution.}
Call the sequence of all assignments and bits that are drawn (or read off) during an execution,
in order, its \emph{history}. Since $\calA$ is deterministic, the history determines the entire
execution, including the transcript. Fix a history $\omega$ in which the coordinates
$i_1,\dots,i_m$ are examined and receive the values $v_1,\dots,v_m$, and in which cells are
created by the queries $q^{(1)},\dots,q^{(t)}$ and receive the bits $u_1,\dots,u_t$. The
lazy-sampling procedure generates $\omega$ with probability $K^{-m}2^{-t}$. The revealing
variant generates $\omega$ if and only if
\begin{enumerate}
\item[(1)] $\sigma(i_j)=v_j$ for all $j\in[m]$, and
\item[(2)] $g(q^{(j)})=u_j$ for all $j\in[t]$.
\end{enumerate}
Event~(1) has probability $K^{-m}$, because $i_1,\dots,i_m$ are distinct. Now fix any $\sigma$
satisfying~(1). The points $q^{(1)},\dots,q^{(t)}$ lie in $t$ different cells, so their keys
are pairwise distinct. Thus $g(q^{(1)}),\dots,g(q^{(t)})$ are the values of $t$ distinct keys,
and event~(2) has probability $2^{-t}$ conditioned on $\sigma$. So the revealing variant also
generates $\omega$ with probability $K^{-m}2^{-t}$.

The two claims together prove the statement for the low-influence process. For the
high-influence process, condition on $c$ and apply what we have just proved to the deterministic
algorithm that simulates $\calA$ and replaces the answer $a$ to every query $q$ by
$a\oplus q_c$ before passing it on to $\calA$.
\end{proof}

\subsection{Indistinguishability of the Two Processes}\label{subsec:indistinguishability}

We now show that the low- and the high-influence process can be told apart only if the hidden
coordinate is touched. We write $\calA(f)\in\{\HI,\LO\}$ for the output of $\calA$ with oracle
access to $f$.

\begin{lemma}[Coupling]\label{lem:coupling}
Let $\calA$ be a deterministic algorithm, let $T$ be the set of touched coordinates at the end
of the interaction of $\calA$ with the low-influence process, and let $c\in[n]$ be uniformly
random and independent of this interaction. Then
\[
\Bigl|\Pr_{\fhi\sim\Dhi}\bigl(\calA(\fhi)=\HI\bigr)-\Pr_{\flo\sim\Dlo}\bigl(\calA(\flo)=\HI\bigr)\Bigr|
\ \le\ \Pr(c\in T)\ =\ \frac{\E[|T|]}{n}.
\]
\end{lemma}
\begin{proof}
By Lemma~\ref{lem:lazy-exact} we may answer the queries by the low- and the high-influence
process instead of $\flo$ and $\fhi$. We couple the two processes as follows. The randomness of
the lazy-sampling procedure consists of the assignments $\sigma(1),\dots,\sigma(n)\in[K]$,
which we may assume to be drawn in advance and read off when a coordinate is examined, and of
bits $u_1,u_2,\dots$, where $u_j$ is the bit of the $j$-th cell that is created. Draw
$\sigma$, $u_1,u_2,\dots$ and $c$ independently and uniformly at random. Run the low-influence
process with $\sigma$ and the bits $u_j$. Run the high-influence process with the hidden
coordinate $c$, the same $\sigma$, and the bits
\[
u'_j:=u_j\oplus q^{(j)}_c,
\]
where $q^{(j)}$ denotes the query that creates the $j$-th cell in the high-influence run. Since
$q^{(j)}$ is determined by $c$, $\sigma$ and $u'_1,\dots,u'_{j-1}$, the bits $u'_1,u'_2,\dots$
are uniformly random and independent of each other and of $(c,\sigma)$. Hence the second run is
a faithful copy of the high-influence process.

We claim that if $c\notin T$, then the two runs have the same transcript, and therefore the
same output. Suppose not, and consider the first query that is answered differently in the two
runs. All earlier answers coincide, so both runs have made the same queries up to and including
this one, which we call $q$. The touched set, the assignments and the cells evolve in a way
that depends only on $\sigma$ and on the sequence of queries; so the two
runs are in the same state after processing $q$. Let $j$ be the index of the cell that contains
$q$ in this state. The low-influence run answers $u_j$, and the high-influence run answers
\[
u'_j\oplus q_c=u_j\oplus q^{(j)}_c\oplus q_c.
\]
Since $c\notin T$, the coordinate $c$ is untouched, and $q$ and $q^{(j)}$ lie in the same cell.
By (I1) we get $q_c=q^{(j)}_c$, so the two answers are equal, a contradiction.

It follows that the outputs of the two runs differ with probability at most $\Pr[c\in T]$,
where $T$ is the final touched set of the low-influence run. This set is a function of $\sigma$
and $u_1,u_2,\dots$, and is therefore independent of $c$, which gives $\Pr[c\in T]=\E[|T|]/n$.
\end{proof}

\begin{lemma}\label{lem:touched}
If $\calA$ makes at most $M$ queries, then $\E[|T|]\le KM$.
\end{lemma}
\begin{proof}
Coordinates are touched only in Step~3, one for each examination. Consider the examinations
triggered by a single query $q\in\calG_\ell$. Each of them assigns the examined coordinate to
$\ell$ with probability exactly $1/K$, independently of everything that happened before, and the
examinations stop the first time this happens. So for every $m\ge 0$ the query triggers more
than $m$ examinations with probability at most $(1-1/K)^m$, and the expected number of
examinations triggered by the query is at most $\sum_{m\ge 0}(1-1/K)^m=K$. Summing over the at
most $M$ queries proves the lemma.
\end{proof}

\begin{proof}[Proof of Theorem~\ref{thm:partition-lb}]
Let $\calA$ be a randomized algorithm that makes at most $M$ queries and distinguishes the two
cases with success probability at least $2/3$. By Lemma~\ref{lem:hard-influences}, every
function in the support of $\Dhi$ satisfies $\MaxInf(f)\ge 1-\eps_G$, and every function in
the support of $\Dlo$ satisfies $\MaxInf(f)\le\eps_G$. Hence
\[
\Pr\bigl[\calA(\fhi)=\HI\bigr]-\Pr\bigl[\calA(\flo)=\HI\bigr]\ \ge\ \frac23-\frac13\ =\ \frac13,
\]
where the probabilities are over $\fhi\sim\Dhi$, $\flo\sim\Dlo$ and the internal randomness of
$\calA$. A randomized algorithm is a distribution over deterministic algorithms, so the same
inequality holds for some deterministic algorithm that makes at most $M$ queries. By
Lemmas~\ref{lem:coupling} and~\ref{lem:touched}, the left-hand side is then at most $KM/n$. We
conclude that $M\ge n/(3K)$.
\end{proof}

\begin{proof}[Proof of Theorem~\ref{thm:lower}]
Let $K:=2^{\lfloor\log(4k)\rfloor}$, so that $K$ is a power of two with $2k<K\le 4k$. Since
$k\le n/(32\log n)$, we have $2K\le 8k\le n$ and therefore
\[
8K\log(2K)\ \le\ 32k\log n\ \le\ n.
\]
Let $G$ be the priority partition with $K$ groups given by
Corollary~\ref{cor:priority-partition}. It satisfies
$\eps_G=\mu(G)+\beta(G)\le 2/K<1/k$. Consequently, every function with $\MaxInf(f)\le\eps_G$
satisfies $\MaxInf(f)\le 1/k$, and every function with $\MaxInf(f)\ge 1-\eps_G$ satisfies
$\MaxInf(f)\ge 1-1/k$. An algorithm as in the theorem therefore also distinguishes
$\MaxInf(f)\ge 1-\eps_G$ from $\MaxInf(f)\le\eps_G$ with success probability at least $2/3$,
and by Theorem~\ref{thm:partition-lb} it must make at least $n/(3K)\ge n/(12k)$ queries.
\end{proof}

\begin{remark}[The range of $k$]\label{rem:range}
The condition $k=O(n/\log n)$ in Theorem~\ref{thm:lower} cannot be relaxed by more
than a constant factor. By the theorem of Kahn, Kalai and Linial~\cite{KKL88}, there is an absolute
constant $c_0>0$ such that every $f\colon\bit^n\to\bit$ satisfies
\[
\MaxInf(f)\ \ge\ c_0\cdot p(1-p)\cdot\frac{\log n}{n},\qquad\text{where }p:=\Pr_x[f(x)=1].
\]
Suppose that $k\ge Cn/\log n$ with $C:=100/c_0$. If $\MaxInf(f)\le 1/k$, then
$p(1-p)\le 1/100$ and hence $\min\{p,1-p\}\le 1/50$. On the other hand, every coordinate
satisfies $\Inf_i(f)=2\Pr_x[f(x)=1,\ f(x^{\oplus i})=0]\le 2\min\{p,1-p\}$, so
$\MaxInf(f)\ge 1-1/k$ implies $\min\{p,1-p\}\ge 1/2-1/(2k)$. For such $k$ the two cases are
therefore distinguished with $O(1)$ queries by estimating $p$ from random samples, although
$n/k$ can be as large as $\Theta(\log n)$.
\end{remark}

\section{An Upper Bound for Testing the Maximum Influence}\label{sec:upper}

Section~\ref{sec:lower} showed that testing whether the maximum influence exceeds a prescribed
threshold requires $\Omega(n/k)$ oracle queries. We now show that this lower
bound is essentially optimal by giving a randomized adaptive testing algorithm whose
query complexity is $O(n/(k\eta))$ for testing whether the max variable influence is at least $\eta$ or at most $\eta/k$.

The algorithm partitions the coordinates into small groups and estimates the
influence of each group by repeatedly resampling all coordinates in the group.
Groups whose estimated influence remains small are quickly discarded, while
sampling continues on promising groups. The analysis shows that groups
containing a highly influential coordinate survive with constant probability,
whereas groups containing only low-influence coordinates are discarded after
only $O(1/\eta)$ samples on average.

Throughout this section,
\[
f:\{-1,1\}^n\rightarrow\{-1,1\}.
\]

\subsection{Group Influence}

For a subset $U\subseteq[n]$, recall
\[
P_U:=\Prb_{x\sim\Unif,y\sim N^{(U)}(x)}(f(x)\neq f(y)).
\]
The quantity $P_U$ measures the sensitivity of $f$ to simultaneously resampling
all coordinates in $U$. The testing algorithm estimates these probabilities for
different groups of coordinates. The following lemma relates $P_U$ to the
individual influences.

\begin{lemma}[Group flip probability]\label{lem:group-inf-upper}
   For every nonempty $U \subseteq [n]$:
   \[
   (a)\,\,\,\, P_U=\frac{1}{2}\sum_{S:S\cap U\neq \emptyset }\hat{f}(S)^2;\qquad (b)\,\,\,\,\frac{1}{2}\max_{i\in U}\Inf_i(f)\leq P_U\leq \frac{1}{2}\sum_{i\in U}\Inf_i(f).
   \]
\end{lemma} 
\begin{proof}
    $(a)$. With $q_i:=\Ex_{x\sim\Unif,y\sim N^{(U)}(x)}[x_iy_i]$ equal to 1 for $i\notin U$ and 0 for $i\in U$,
    \begin{align*}
    P_U =& \frac{1}{2} - \frac{1}{2}\Ex_{x\sim\Unif,y\sim N^{(U)}(x)}[f(x)f(y)]=\frac{1}{2} - \frac{1}{2}\sum_{S}\hat{f}(S)^2\prod_{i\in S}q_i\\
    =&\frac{1}{2} - \frac{1}{2}\sum_{S:S\cap U=\emptyset }\hat{f}(S)^2=\frac{1}{2}\sum_{S:S\cap U\neq\emptyset }\hat{f}(S)^2.
    \end{align*}

    $(b).$ The lower bound directly follows from (a) and the fact that, for every $i\in U$, \[
    \Inf_i(f)=\sum_{S:i\in S}\hat{f}(S)^2\leq \sum_{S:S\cap U\neq\emptyset}\hat{f}(S)^2.
    \] For the upper bound, let $U = \{i_1, i_2, \dots, i_u\}$, where $|U| = u$. We construct a sequence of random variables $\bz^{(0)}, \bz^{(1)}, \dots, \bz^{(u)}$ as follows. Let $\bz^{(0)} = \bx$. For each $m \in \{1, \dots, u\}$, define \[
    \bz^{(m)}|\bz^{(m-1)}\quad\sim \quad N^{(\{i_m\})}(\bz^{(m-1)}).
    \] That is, $\bz^{(m)}$ is obtained from $\bz^{(m-1)}$ by replacing the $i_m^{th}$ coordinate with a draw from $\Unif\{-1,1\}$.
    By the construction, the final vector $\bz^{(u)}$ is distributed exactly as $\by \sim N^{(U)}(\bx)$, and every $\bz^{(m)}$ is uniformly distributed. 
    
    Now, if the starting value $f(\bz^{(0)})$ differs from the final value $f(\bz^{(u)})$, at least one step in the sequence must have caused the function's value to change. By a union bound, 
    \[
    \Pr_{\bx, \by}[f(\bx) \neq f(\by)] = \Pr\left[ f(\bz^{(0)}) \neq f(\bz^{(u)}) \right] \leq \sum_{m=1}^{u} \Pr\left[ f(\bz^{(m-1)}) \neq f(\bz^{(m)}) \right]
    \]
    Consider a single step $m$. The vectors $\bz^{(m-1)}$ and $\bz^{(m)}$ are identical in every coordinate except potentially at index $i_m$. The scenario $f(\bz^{(m-1)}) \neq f(\bz^{(m)})$ can occur if and only if (1), the coordinate $i_m$ is influential at the rest of the coordinates on the vector $\bz^{(m-1)}$, that is, 
    \begin{align}\label{eq:single-flip}
    f\left(\bz^{(m-1)}\right) \neq f\left(\left(\bz^{(m-1)}\right)^{\oplus i_m}\right),
    \end{align}
    and (2), $\bz^{(m)}\neq\bz^{(m-1)}$.
    By definition, the probability of the inequality (\ref{eq:single-flip}) occurring over a uniform choice of $\bz^{(-i_m)}$ is exactly the influence $\Inf_{i_m}(f)$. Moreover, $\Pr(\bz^{(m)}\neq\bz^{(m-1)})=1/2$. Because $\bz^{(m-1)}$ is independent to the $i_m^{th}$ coordinate of $\bz^{(m)}$, we can factor these probabilities:
    \begin{align*}
    &\Pr\left[ f(\bz^{(m-1)}) \neq f(\bz^{(m)}) \right] \\
    = &\Pr_{\bz^{(m-1)}}\left[ f\left(\bz^{(m-1)}\right) \neq f\left(\left(\bz^{(m-1)}\right)^{\oplus i_m}\right)\right] \cdot \Pr_{\bz^{(m)}}\left[\bz^{(m)}_{i_m} \neq \bz^{(m-1)}_{i_m}|\bz^{(m-1)}\right]\\
    =& \Inf_{i_m}(f) \cdot \frac{1}{2}
    \end{align*}
    Substituting this individual step probability back into our union bound summation yields:$$\Pr_{\bx, \by}[f(\bx) \neq f(\by)] \leq \sum_{m=1}^{u} \frac{1}{2} \cdot \Inf_{i_m}(f) = \frac{1}{2} \sum_{i \in U} \Inf_{i}(f).$$
\end{proof}

\subsection{The Testing Algorithm}

Partition the coordinates into groups of size $\lfloor k/16\rfloor$. The
algorithm repeatedly samples random pairs $(x,y)$, where $y$ is obtained by resampling one
group of coordinates on $x$ at a time. Whenever $f(x)\neq f(y)$, the group accumulates one unit of
evidence that it may contain a highly influential coordinate. Sampling stops
once either the evidence falls below a prescribed threshold or the global query
budget is exhausted.

\begin{framed}

\noindent\textbf{Input:} Query access to $f : \{-1,1\}^n \to \{-1,1\}$, influence parameters $\eta \in(0,1]$ and $16\le k\le n$. 
\\\textbf{Output:} ``$\HI$" (max variable influence $\ge \eta$) or ``$\LO$" (max variable influence $\le \eta/k$).
\vspace{0.2in}
    \\Description of $\TMI(f,\eta,k)$:
\begin{enumerate}
\item Let $\sfk=\lfloor k/16\rfloor$, $M=\lceil n / \sfk\rceil$, $\gamma=1/\lceil 4/\eta\rceil$. Arbitrarily partition the $n$ variables into $M$ disjoint groups $\bU_1, \bU_2, \dots, \bU_M$ where $\bU_i$ has size $\sfk$ for $i\in[M-1]$, and $\bU_M$ has size $n-(M-1)\cdot \sfk$. Set $\bY=0.$
\item For each group $\bU \in \{\bU_1, \dots, \bU_M\}$:\begin{enumerate}\item Initialize $t = 0$, $\bC_0=1$.\item \textbf{while} TRUE:\begin{enumerate}\item $t \gets t + 1;$ $\bY\gets\bY+1$.
\item Sample $\mathbf{x} \sim \text{Unif}\{-1,1\}^n$. Sample $\mathbf{y} \sim N^{(\bU)}(\mathbf{x})$ by flipping each coordinate in $\bU$ independently with probability $1/2$.
\item \textbf{if} $f(\mathbf{x}) \neq f(\mathbf{y})$, $\bC_t \gets \bC_{t-1} + 1$. \textbf{else if} $f(\mathbf{x}) = f(\mathbf{y})$, $\bC_t \gets \bC_{t-1}$.
\item\label{step:break-early} \textbf{if} $\bC_t/t \le \gamma$:\hfill // early stop for group $\bU$
\begin{itemize}
\item Mark group $\bU$ as lo-inf.
\item \textbf{break} from the \textbf{while} loop.
\end{itemize}
\item\label{step:break-finally} \textbf{if} $\bY \ge  750\cdot n/(k\eta) $:
\begin{itemize}
\item \textbf{return} $\HI$.
\end{itemize}\end{enumerate}\end{enumerate}\item \textbf{return} $\LO$.
\end{enumerate}\end{framed}
\begin{figure}[H]
    \vspace{-10pt}
    \caption{The $\TMI$ algorithm.} \label{alg:tmi}
\end{figure}

\subsection{Random-Walk Interpretation}

The stopping rule admits a simple interpretation as a one-dimensional random
walk. Fix a group $U$. Let $\bX_1,\bX_2,\ldots$ denote the Bernoulli indicators corresponding to the
events $f(x)\neq f(y)$, and define
\[\bW_t
=
1+\sum_{i=1}^t(\bX_i-\gamma),
\]
so that $\bW_t$ is a random walk where
    \[
    \bW_0=1, \qquad \bW_t=\begin{cases}
        \bW_{t-1}+1-\gamma&\text{with probability }P_U 
        \\\bW_{t-1}-\gamma&\text{with probability }1-P_U.
    \end{cases}
    \] Furthermore, the stopping conditions $\bC_t/t\leq \gamma$ for group $U$ implies our definition for the stopping time of the random walk:
    $$\btau := \min \left\{ t \ge 1 : \frac{1 + \sum_{i=1}^t \bX_i}{t} \le \gamma \right\}=\min \left\{ t \ge 1 : \bW_t\leq0 \right\},$$
    i.e. the first hitting time for $\bW_t$ to reach or cross $0$. Our goal then boils down to the following helper claims.
The algorithm stops exploring a group precisely when this random walk first
reaches the origin. Groups containing only low-influence coordinates have
negative drift and are discarded quickly, while groups containing a highly
influential coordinate have positive drift and survive with constant
probability.

 \begin{claim}\label{clm:low-exp-hitting-time}
        Suppose for some group $U$, $P_U\leq \eta/32$. Then $\Ex[\btau]\leq \frac{200}{27\eta}.$
    \end{claim}
    \begin{proof}
        Fix $m\geq1$ and consider the bounded stopping time $\btau\wedge m:=\min(\btau,m)$. Since the $\bX_t$ are i.i.d.\ and bounded, we apply Wald's equation and obtain
        \[
        \Ex[\bW_{\btau\wedge m}] = 1 + \Ex[\btau\wedge m] \cdot \Ex\left[\bX_t-\gamma\right]=1 + \Ex[\btau\wedge m] \cdot (P_U-\gamma) \le 1 - \Ex[\btau\wedge m] \cdot\frac{27\eta}{160}
        \]
        as $\gamma=1/\lceil4/\eta\rceil>\eta/5.$ Before time $\btau$ the walk is positive, and each downward step has magnitude $\gamma$, so $\bW_{\btau\wedge m}\geq-\gamma\geq-1/4$. Thus, $\Ex[\btau\wedge m]\leq \frac{5}{4}\cdot\frac{160}{27\eta}=\frac{200}{27\eta}$ for every $m$, and letting $m\to\infty$ gives $\Ex[\btau]\leq \frac{200}{27\eta}$ by monotone convergence.
    \end{proof}
\begin{claim}\label{clm:hi-prob-non-return}
        Suppose for some group $U$, $P_U\geq \eta/2$. Then with probability at least $0.796,$ $\btau=\infty$. 
    \end{claim}
    \begin{proof}
        For any $a\neq b$, let us use 
        \[
        q_{(a,b)}:=\Pr(\bW_t= b\text{ for some }t\geq s|\bW_s=a)
        \]
        to denote the probability that starting from $a$, the random walk eventually hits $b$. Notice that all steps taken in the random walk are integer multiples of $\gamma=1/\lceil4/\eta\rceil$, so at time $\btau$, $\bW_{\btau}=0$. Therefore, the claim statement is equivalent to $q_{(1,0)}\leq 0.204$. Define $r:=q_{(1,1-\gamma)}$. Notice that $q_{(a,a-\gamma)}=r$ for all $a\in \R$ since the random walk is invariant under translation. Consider the probability that starting from $2-\gamma$, eventually the random walk reaches or cross $1-\gamma:$
        \begin{align*}
            q_{(2-\gamma,1-\gamma)}
            =&\Pr(\bW_t= 1-\gamma\text{ for some }t\geq s|\bW_s=2-\gamma)\\
            =&\Pr(\bW_{s_1}=2-2\gamma\text{ for some }s_1\geq s,\bW_t= 1-\gamma\text{ for some }t\geq s_1|\bW_s=2-\gamma)\\
            =&\Pr(\bW_{s_1}=2-2\gamma\text{ for some }s_1\geq s|\bW_s=2-\gamma)\\
            &\cdot\Pr(\bW_t= 1-\gamma\text{ for some }t\geq s_1|\bW_s=2-\gamma,\bW_{s_1}=2-2\gamma\text{ for some }s_1\geq s)\\
            =&q_{(2-\gamma,2-2\gamma)}\cdot \Pr(\bW_t= 1-\gamma\text{ for some }t\geq s_1|\bW_{s_1}=2-2\gamma\text{ for some }s_1)\\
            =&\prod_{i=1}^{1/\gamma}q_{(2-i\cdot\gamma,2-(i+1)\cdot\gamma)}\tag{by induction}\\
            =&r^{1/\gamma}.
        \end{align*}
        Using this equality, we expand $r$:
        \begin{align*}
            r=&\Pr(\bW_t=1-\gamma\text{ for some }t\geq s|\bW_s=1)\\
            =&\Pr(\bW_t=1-\gamma\text{ for some }t\geq s|\bW_s=1,\bW_{s+1}=1-\gamma)
            \cdot \Pr(\bW_{s+1}=1-\gamma|\bW_s=1)\\
            &+\Pr(\bW_t=1-\gamma\text{ for some }t\geq s|\bW_s=1,\bW_{s+1}=2-\gamma)\cdot \Pr(\bW_{s+1}=2-\gamma|\bW_s=1)\\
            =&1-P_U+q_{(2-\gamma,1-\gamma)}\cdot P_U\\
            =&P_U\cdot r^{1/\gamma}+1-P_U.
        \end{align*}
        We rewrite the above equality and take the powers on both sides to obtain
        \begin{align}\label{eq:return-prob}
            r^{1/\gamma}=(1-P_U(1-r^{1/\gamma}))^{1/\gamma}<\exp(-P_U(1-r^{1/\gamma})/\gamma)\leq\exp(-2+2r^{1/\gamma}).
        \end{align}The inequality is strict if $r^{1/\gamma}\neq 1$. Since our random walk has a positive drift, the walk is not guaranteed to return, implying $r<1$. Hence $r^{1/\gamma}\neq 1$.
        Moreover, the function $h(x)=x-\exp(-2+2x)$ is increasing on $(-\infty,1-\ln(2)/2)$ and decreasing on $(1-\ln(2)/2,\infty)$. With the principal branch $W_0$ of the Lambert W function, the root of $h$ in $(0,1)$ is given by $x = -\frac{1}{2} W_{0}(-2e^{-2}) \approx 0.2032$ (the branch $W_{-1}$ gives the other root $x=1$). Hence, the inequality at (\ref{eq:return-prob}) implies that $r^{1/\gamma}<0.204$.

        Finally, by the same argument we used for computing $q_{(2-\gamma,1-\gamma)}$, $q_{(1,0)}=r^{1/\gamma}<0.204.$
    \end{proof}

    \begin{theorem} Given the query access to the unknown Boolean function $f:\{-1,1\}^n\to\{-1,1\}$, two influence parameters $\eta\in(0,1],16\leq k\leq n$, the adaptive algorithm $\TMI$ makes $O(\frac{n}{k \eta})$ queries, with probability at least $2/3$,  outputs $\HI$ if there exists an index $c\in[n]$ such that $\Inf_c(f)\geq \eta$, and outputs $\LO$ if for all indices $i\in[n],$ $\Inf_i(f)\leq \eta/k$.
\end{theorem}
\begin{proof}
    (Query complexity) Every iteration of the while loop makes two queries and increases $\bY$ by one. Once $\bY\geq750n/(k\eta)$, the algorithm halts in the current iteration unless the current group is stopped early. In that case it halts in the first iteration for the next group, if there is one, because $\bC_1/1\geq1>\gamma$. Hence at most $2(\lceil750n/(k\eta)\rceil+1)=O(n/(k\eta))$ queries are made.

    (Low case) By Lemma~\ref{lem:group-inf-upper}, for any $U\subset[n]$ of size $\sfk=\lfloor k/16\rfloor$ or $n-(M-1)\cdot\sfk\leq \sfk$, we must have $P_U\leq \frac{1}{2}\cdot \eta/k\cdot \sfk\leq\eta/32$. Notice that the time the algorithm breaks from the while loop in step \ref{step:break-early} is exactly the stopping time $\btau$ of $\bW_t:=\bC_t-t\cdot \gamma$. Moreover, if we define $\btau_i$ to be the time the algorithm breaks from the while loop for group $U_i$, then $\bY$, after the iteration for group $U_i$ in step 2, equals $\sum_{j=1}^i\btau_j$. Hence, the algorithm outputs $\HI$ only if $\sum_{j=1}^M\btau_j>750n/(k\eta)$. By Claim~\ref{clm:low-exp-hitting-time}, 
        \[
        \Ex\left[\sum_{j=1}^M\btau_j\right]\leq\frac{200}{27\eta}\cdot M=\frac{200}{27\eta}\cdot \left\lceil\frac{n}{\lfloor k/16\rfloor}\right\rceil\leq \frac{200}{27\eta}\cdot \frac{33n}{k}<250n/(k\eta).
        \]
        Here we used $\lfloor k/16\rfloor\geq k/32$ and $n/k\geq1$. By Markov's inequality, with probability at most $1/3$, $\sum_{j=1}^M\btau_j>750n/(k\eta)$ in which case the algorithm incorrectly outputs $\HI$.
        
    (High case) There exists a group $\bU\in\{\bU_1,\ldots,\bU_M\}$ such that $c\in\bU$. By Lemma~\ref{lem:group-inf-upper}, $P_{\bU}\geq \Inf_c(f)/2\geq \eta/2$. Now, if $\bY\geq 750n/(k\eta)$ prior to the algorithm reaching $\bU$ in step 2, the algorithm halts and returns $\HI$. Thus, we assume at the time when the algorithm run the while loop for $\bU$, $\bY<750n/(k\eta)$. Claim~\ref{clm:hi-prob-non-return} suggests that with probability at least $0.796$, $\btau=\infty$ for the group $\bU$. That is, $\bW_t=\bC_t-t\cdot \gamma>0$ for all $t\in\Z^+$. Hence, with probability at least $0.796>2/3,$ for $t\in[750n/(k\eta)]$, $\bC_t/t>\gamma$, and the algorithm never breaks early at step \ref{step:break-early} for the group $\bU$. Hence, condition \ref{step:break-finally} will be met first and the algorithm will halt and return $\HI$.
\end{proof}

\section{Estimating the Maximum Influence under Bounded Total Influence}\label{sec:upper-est}

In this section we consider functions $f\colon\pmbit^n\to\pmbit$ whose total influence is at
most $s$, and we prove Theorem~\ref{thm:est-intro}: $\MaxInf(f)$ can be \emph{estimated} to
within an additive error $\delta$ using $\poly(s,1/\delta)$ queries, with no dependence on $n$.
The detailed statement is Theorem~\ref{thm:est} at the end of the section.

Throughout the section we assume that $0<\delta\le 1$, since for $\delta>1$ the output $0$ is
always correct, and that $s\ge 1$, which is no loss of generality since $s$ is only an upper
bound on $\Inf(f)$.

\paragraph{Overview.} The algorithm has two stages.
\begin{enumerate}
\item \emph{Find the influential coordinates.} We use the coordinate-oracle algorithm of De,
Mossel and Neeman~\cite{DMN19} as a black box. It does not output the indices of the influential
coordinates. Instead it outputs a small family of \emph{oracles}, functions that we can
evaluate at any point, each of which is close to a dictator $\pm x_i$ for some unknown
coordinate $i$. Every coordinate with large \emph{low-degree} influence has its own oracle. The
first ingredient of our analysis is that, when the total influence is bounded, every coordinate
with large influence also has large low-degree influence (Lemma~\ref{lem:low-deg}). Hence every
coordinate that may attain the maximum influence has an oracle.
\item \emph{Estimate the influence behind each oracle.} Given an oracle for $\pm x_i$, we
estimate $\Inf_i(f)$ without knowing $i$. Multiplying $f$ by the oracle shifts its Fourier
weight, and the influence of coordinate $i$ can be read off from the noise stabilities of $f$
and of $f\cdot(\pm x_i)$, both of which can be estimated by random sampling
(Lemma~\ref{lem:est-inf}). The algorithm outputs the largest estimate.
\end{enumerate}

\subsection{Noise Stability and Low-Degree Influence}

For $\rho\in[0,1]$ and $x\in\pmbit^n$, let $y\sim N_\rho(x)$ denote the random string obtained
from $x$ by setting, independently for each coordinate $j$, $y_j=x_j$ with probability
$(1+\rho)/2$ and $y_j=-x_j$ otherwise. If $x$ is uniformly random, then so is $y$. The
\emph{noise stability} of $h\colon\pmbit^n\to\pmbit$ is
\[
\Stab_\rho(h):=\Ex_{x\sim\Unif,\ y\sim N_\rho(x)}\bigl[h(x)h(y)\bigr]=\sum_{S\subseteq[n]}\hat h(S)^2\rho^{|S|}.
\]
For $i\in[n]$ we write $\Dict_i(x):=x_i$ for the $i$-th dictator.

\begin{definition}[Low-degree influence]\label{def:low-deg-inf}
For $f\colon\pmbit^n\to\pmbit$, $i\in[n]$ and $d>0$, the \emph{degree-$d$ influence} of
coordinate $i$ is
\[
\Inf_i^{\le d}(f):=\sum_{S\ni i,\ |S|\le d}\hat f(S)^2.
\]
\end{definition}

Since $\Inf_i(f)=\sum_{S\ni i}\hat f(S)^2$, we always have $\Inf_i^{\le d}(f)\le\Inf_i(f)$.
The next lemma shows that bounded total influence forces the reverse inequality, up to a factor,
for every coordinate of large influence.

\begin{lemma}[High influence implies high low-degree influence]\label{lem:low-deg}
Suppose that $\Inf(f)\le s$. Let $i\in[n]$ with $\Inf_i(f)>0$, and let $0<c<1$. If
$d\ge s/\bigl((1-c)\Inf_i(f)\bigr)$, then
\[
\Inf_i^{\le d}(f)\ \ge\ c\cdot\Inf_i(f).
\]
\end{lemma}

\begin{proof}
The Fourier weight of coordinate $i$ on sets of size larger than $d$ is
$\Inf_i(f)-\Inf_i^{\le d}(f)$. Each such set contributes at least $d$ times its weight to the
total influence, so
\[
s\ \ge\ \Inf(f)\ =\ \sum_{S}|S|\,\hat f(S)^2
\ \ge\ \sum_{S\ni i,\ |S|>d}|S|\,\hat f(S)^2
\ \ge\ d\sum_{S\ni i,\ |S|>d}\hat f(S)^2
\ =\ d\,\bigl(\Inf_i(f)-\Inf_i^{\le d}(f)\bigr).
\]
Hence $\Inf_i(f)-\Inf_i^{\le d}(f)\le s/d\le(1-c)\Inf_i(f)$.
\end{proof}

\subsection{Coordinate Oracles}

We use the following notion and result of De, Mossel and Neeman.

\begin{definition}[$\nu$-oracle, {\cite[Definition~3.2]{DMN19}}]\label{def:oracle}
Let $S\subseteq[n]$, $0<\nu\le 1/8$ and $\delta'>0$. A family $\calD$ of functions
$\pmbit^n\to\pmbit$ is a \emph{$\nu$-oracle for $S$ with error $\delta'$} if
\begin{enumerate}
\item every $g\in\calD$ is $\nu$-close to $\Dict_i$ or to $-\Dict_i$ for some $i\in S$, that is,
$\Prb_{x\sim\Unif}(g(x)\neq\pm x_i)\le\nu$ (this $i$ is unique, since $\nu\le 1/8$);
\item for every $i\in S$ there is exactly one $g\in\calD$ that is $\nu$-close to $\Dict_i$ or to
$-\Dict_i$; and
\item for every $g\in\calD$ and every $x\in\pmbit^n$, there is a randomized procedure that
computes $g(x)$ correctly with probability at least $1-\delta'$ using
$N_1=\poly(d,\log(1/\delta'))$ queries to $f$, where $d$ is the degree parameter of
Lemma~\ref{lem:cco}.
\end{enumerate}
\end{definition}

\begin{lemma}[Coordinate oracles, {\cite[Lemma~3.6]{DMN19}}]\label{lem:cco}
There is an algorithm $\CCO(f,d,\tau,\nu,\delta')$ that receives oracle access to
$f\colon\pmbit^n\to\pmbit$, an integer degree parameter $d\ge1$, accuracy parameters
$0<\tau\le1$ and $\nu\le 1/8$, and a confidence parameter $\delta'>0$, and has the following guarantees.
\begin{enumerate}
\item With probability at least $1-\delta'$, there is a set
$S\supseteq\{i\in[n]:\Inf_i^{\le d}(f)\ge\tau^2/d^2\}$ such that the output $\calD$ is a
$\nu$-oracle for $S$ with error $\delta'$.
\item The output contains $|\calD|\le N_2:=C\,d^{12}\tau^{-12}\log^2(1/\delta')$ oracles, where
$C$ is an absolute constant.
\item The algorithm makes $\nu^{-1}\cdot\poly(d,\tau^{-1},\log(1/\delta'))$ queries to $f$.
\end{enumerate}
\end{lemma}

\begin{remark}\label{rem:tau}
The condition $\tau\le1$ is needed. Since $\sum_i\Inf_i^{\le d}(f)\le d$, at most $d^3/\tau^2$
coordinates satisfy $\Inf_i^{\le d}(f)\ge\tau^2/d^2$, and for $\tau\le1$ this number is at most
$d^{12}\tau^{-12}$. For larger $\tau$ the bound on $|\calD|$ can fail: if $f$ is the parity of $d$
variables and $\tau=d/2$, then $S$ contains all $d$ of these variables, so $|\calD|\ge d$, whereas
$d^{12}\tau^{-12}=2^{12}$ does not grow with $d$.
\end{remark}

\subsection{Reading off the Influence of a Coordinate}

We now show how to estimate $\Inf_i(f)$ given exact query access to a signed dictator
$g=\sigma\Dict_i$, without knowing $i$ or $\sigma$. In the algorithm, $g$ will be one of the
oracles of Lemma~\ref{lem:cco}; we deal with the fact that the oracles are only close to
dictators in the proof of Theorem~\ref{thm:est}. Throughout we use the parameters
\[
d:=\frac{8s}{\delta^2}\qquad\text{and}\qquad\rho:=1-\frac{\delta^3}{32s}.
\]
Since $s\ge 1$ and $\delta\le 1$, we have $\rho\in[31/32,1)$.

\paragraph{The quantity to estimate.} For $i\in[n]$, define
\[
\Theta_i(f):=\sum_{S\ni i}\hat f(S)^2\rho^{|S|-1}.
\]
This is a damped version of $\Inf_i(f)=\sum_{S\ni i}\hat f(S)^2$. It can be expressed through
two noise stabilities, which is what makes it accessible without knowing $i$.

\begin{claim}\label{clm:theta}
For $g=\sigma\Dict_i$ with $\sigma\in\pmbit$,
\[
\Stab_\rho(f g)-\rho\,\Stab_\rho(f)\ =\ (1-\rho^2)\,\Theta_i(f).
\]
\end{claim}

\begin{proof}
Since $\chi_S(x)\cdot x_i=\chi_{S\triangle\{i\}}(x)$, multiplying $f$ by $g$ moves the Fourier
coefficient of every set $S$ to the set $S\triangle\{i\}$ and multiplies it by $\sigma$. Hence
$\widehat{fg}(S)^2=\hat f(S\triangle\{i\})^2$ for every $S$, and
\[
\Stab_\rho(fg)=\sum_S\hat f(S)^2\rho^{|S\triangle\{i\}|}
=\sum_{S\ni i}\hat f(S)^2\rho^{|S|-1}+\sum_{S\not\ni i}\hat f(S)^2\rho^{|S|+1}.
\]
Subtracting $\rho\,\Stab_\rho(f)=\sum_{S\ni i}\hat f(S)^2\rho^{|S|+1}+\sum_{S\not\ni i}\hat f(S)^2\rho^{|S|+1}$,
the sets not containing $i$ cancel, and each set $S\ni i$ contributes
$\hat f(S)^2(\rho^{|S|-1}-\rho^{|S|+1})=(1-\rho^2)\,\hat f(S)^2\rho^{|S|-1}$.
\end{proof}

\begin{claim}\label{clm:theta-close}
If $\Inf(f)\le s$, then $|\Theta_i(f)-\Inf_i(f)|\le\delta/2$ for every $i\in[n]$.
\end{claim}

\begin{proof}
Since $0<\rho<1$, every term of $\Theta_i(f)$ is at most the corresponding term of
$\Inf_i(f)$, so $0\le\Theta_i(f)\le\Inf_i(f)$. We distinguish two cases.

\emph{Case $\Inf_i(f)<\delta/2$.} Then $0\le\Inf_i(f)-\Theta_i(f)\le\Inf_i(f)<\delta/2$.

\emph{Case $\Inf_i(f)\ge\delta/2$.} Lemma~\ref{lem:low-deg} with $c=1-\delta/4$ applies, since
$s/\bigl((\delta/4)\Inf_i(f)\bigr)\le 8s/\delta^2=d$, and gives
$\Inf_i^{\le d}(f)\ge(1-\delta/4)\Inf_i(f)$. For $|S|\le d$ we have $\rho^{|S|-1}\ge\rho^d$,
and by Bernoulli's inequality
\[
\rho^d=\Bigl(1-\frac{\delta^3}{32s}\Bigr)^{8s/\delta^2}\ \ge\ 1-\frac{8s}{\delta^2}\cdot\frac{\delta^3}{32s}\ =\ 1-\frac\delta4 .
\]
Keeping only the sets of size at most $d$, we obtain
\[
\Theta_i(f)\ \ge\ \rho^d\,\Inf_i^{\le d}(f)\ \ge\ \Bigl(1-\frac\delta4\Bigr)^2\Inf_i(f)\ \ge\ \Bigl(1-\frac\delta2\Bigr)\Inf_i(f),
\]
so $0\le\Inf_i(f)-\Theta_i(f)\le\frac\delta2\Inf_i(f)\le\frac\delta2$.
\end{proof}

\begin{lemma}[Estimating one influence]\label{lem:est-inf}
Suppose that $\Inf(f)\le s$, and let $g=\sigma\Dict_i$ for some unknown $i\in[n]$ and
$\sigma\in\pmbit$. For $0<\eps<1$, let
\[
N_3:=\Bigl\lceil 2^{15}\cdot\frac{s^2}{\delta^8}\cdot\ln\frac4\eps\Bigr\rceil.
\]
Draw $N_3$ independent pairs $(x^{(t)},y^{(t)})$ with $x^{(t)}\sim\Unif$ and
$y^{(t)}\sim N_\rho(x^{(t)})$, query $f$ and $g$ at all $2N_3$ points, and let
\[
\widehat{\Stab}(fg):=\frac1{N_3}\sum_{t=1}^{N_3}f(x^{(t)})f(y^{(t)})g(x^{(t)})g(y^{(t)}),
\qquad
\widehat{\Stab}(f):=\frac1{N_3}\sum_{t=1}^{N_3}f(x^{(t)})f(y^{(t)}).
\]
Then the estimate
\[
\widehat{\Inf}_i:=\frac{\widehat{\Stab}(fg)-\rho\,\widehat{\Stab}(f)}{1-\rho^2}
\]
satisfies $|\widehat{\Inf}_i-\Inf_i(f)|\le\delta$ with probability at least $1-\eps$.
\end{lemma}

\begin{proof}
By Claim~\ref{clm:theta}, $\Theta_i(f)=\bigl(\Stab_\rho(fg)-\rho\,\Stab_\rho(f)\bigr)/(1-\rho^2)$,
and by Claim~\ref{clm:theta-close}, $\Theta_i(f)$ is within $\delta/2$ of $\Inf_i(f)$. It
therefore suffices to show that $|\widehat{\Inf}_i-\Theta_i(f)|\le\delta/2$ with probability at
least $1-\eps$.

Each of $\widehat{\Stab}(fg)$ and $\widehat{\Stab}(f)$ is the average of $N_3$ independent
$\pm1$-valued random variables with mean $\Stab_\rho(fg)$ and $\Stab_\rho(f)$, respectively.
Let $t_0:=\delta^4/(128s)$. By Hoeffding's inequality and the choice of $N_3$, each of them
deviates from its mean by more than $t_0$ with probability at most
$2e^{-N_3t_0^2/2}\le\eps/2$. If neither deviates by more than $t_0$, then, since
$1-\rho^2\ge 1-\rho=\delta^3/(32s)$,
\[
\bigl|\widehat{\Inf}_i-\Theta_i(f)\bigr|
\ \le\ \frac{t_0+\rho\,t_0}{1-\rho^2}
\ \le\ \frac{2t_0}{1-\rho}
\ =\ \frac{2\delta^4}{128s}\cdot\frac{32s}{\delta^3}
\ =\ \frac\delta2 .
\]
A union bound over the two estimates completes the proof.
\end{proof}

\subsection{The Algorithm}

We combine Lemmas~\ref{lem:cco} and~\ref{lem:est-inf}. In addition to $d$ and $\rho$ we set
\[
\tau:=1 .
\]
We run $\CCO$ with the integer degree parameter $\lfloor d\rfloor$, which is no loss because
$\Inf_i^{\le d}(f)=\Inf_i^{\le\lfloor d\rfloor}(f)$. Since $d\ge8$, we have $\lfloor d\rfloor\ge d/2$, so
the threshold in Lemma~\ref{lem:cco} satisfies
\begin{equation}\label{eq:threshold}
\frac{\tau^2}{\lfloor d\rfloor^2}\ \le\ \frac{4}{d^2}\ =\ \frac{\delta^4}{16s^2}\ \le\ \frac\delta4 .
\end{equation}
We run $\CCO$ with confidence parameter $\delta'=\nu$, and we use the confidence parameter
$\eps:=1/(10N_2)$ in Lemma~\ref{lem:est-inf}. With these choices $N_2\le C\,d^{12}\log^2(1/\nu)
=C\,(8s/\delta^2)^{12}\log^2(1/\nu)$, and $N_3=O\bigl(s^2\delta^{-8}\log(N_2)\bigr)$. Since the product
$N_2N_3$ depends on $\nu$ only through polylogarithmic factors, we can choose
$\nu=1/\poly(s,1/\delta)$ such that
\begin{equation}\label{eq:nu}
\nu\le\frac1{10}\qquad\text{and}\qquad 4\nu\cdot N_2N_3\le\frac1{10}.
\end{equation}

\begin{framed}
\noindent$\EMI(f,s,\delta)$
\begin{enumerate}
\item Set $d,\rho,\tau,\nu,\eps,N_3$ as above.
\item Run $\CCO(f,\lfloor d\rfloor,\tau,\nu,\nu)$ to obtain a family $\calD$ of oracles.
\item For each $g\in\calD$, compute the estimate $\widehat{\Inf}_g$ of
Lemma~\ref{lem:est-inf} with the confidence parameter $\eps$, where every value of $g$ is
computed by the randomized evaluation procedure of Definition~\ref{def:oracle} with error
probability $\nu$.
\item Output $\max\bigl(\{0\}\cup\{\widehat{\Inf}_g:g\in\calD\}\bigr)$.
\end{enumerate}
\end{framed}

The value $0$ in the last step guarantees a nonnegative output, even if $\calD$ is empty or
contains only oracles of coordinates with small influence.

\begin{theorem}[Detailed statement of Theorem~\ref{thm:est-intro}]\label{thm:est}
Let $s\ge1$ and $\delta\in(0,1]$, and let $f\colon\pmbit^n\to\pmbit$ satisfy $\Inf(f)\le s$.
With $d=8s/\delta^2$, $\rho=1-\delta^3/(32s)$, $\tau=1$ and $\nu=1/\poly(s,1/\delta)$
chosen as above, the algorithm $\EMI(f,s,\delta)$ makes $\poly(s,1/\delta)$ queries to $f$, and
with probability at least $7/10$ its output $\widehat M$ satisfies
$\bigl|\widehat M-\MaxInf(f)\bigr|\le\delta$.
\end{theorem}

\begin{proof}
\emph{Query complexity.} By Lemma~\ref{lem:cco}, the call to $\CCO$ makes
$\nu^{-1}\poly(d,\tau^{-1},\log(1/\nu))=\poly(s,1/\delta)$ queries. For each of the at most
$N_2$ oracles, Step~3 queries $f$ at $2N_3$ points and evaluates $g$ at $2N_3$ points, at a cost
of $N_1=\poly(d,\log(1/\nu))$ queries per evaluation. In total, Step~3 makes at most
$2N_2N_3(1+N_1)=\poly(s,1/\delta)$ queries.

\emph{Correctness.} We bound the probability of three bad events.

\begin{enumerate}
\item[(E1)] \emph{$\CCO$ fails.} By Lemma~\ref{lem:cco} and~\eqref{eq:threshold}, with probability at least
$1-\nu\ge 9/10$ the family $\calD$ is a $\nu$-oracle for a set
$S\supseteq\{i:\Inf_i^{\le d}(f)\ge\delta/4\}$. Assume this from now on. For every $g\in\calD$, let
$i_g\in S$ and $\sigma_g\in\pmbit$ be such that $g$ is $\nu$-close to $\sigma_g\Dict_{i_g}$.
The map $g\mapsto i_g$ is a bijection from $\calD$ to $S$.

\item[(E2)] \emph{Some evaluation of an oracle is wrong.} Say that an evaluation of an oracle
$g$ at a point $z$ is \emph{wrong} if the value returned by the evaluation procedure differs from
$\sigma_g z_{i_g}$. Every point $z$ at which an oracle is evaluated is uniformly distributed
(it is either some $x^{(t)}$ or some $y^{(t)}$) and independent of $\calD$. So an evaluation is
wrong only if $g(z)\neq\sigma_g z_{i_g}$, which has probability at most $\nu$, or if the
evaluation procedure errs, which has probability at most $\nu$. There are at most $2N_2N_3$
evaluations, so by a union bound and~\eqref{eq:nu}, some evaluation is wrong with probability at
most $2N_2N_3\cdot2\nu\le1/10$.

\item[(E3)] \emph{Some estimate of the ideal run is inaccurate.} Consider the
\emph{ideal} run of Step~3, which uses the same random points but replaces each oracle $g$ by
the exact signed dictator $\sigma_g\Dict_{i_g}$. The actual run and the ideal run produce the
same estimates unless some evaluation is wrong. By Lemma~\ref{lem:est-inf}, in the ideal run each
estimate satisfies $|\widehat{\Inf}_g-\Inf_{i_g}(f)|\le\delta$ with probability at least
$1-\eps$, so by a union bound over the at most $N_2$ oracles, some estimate of the ideal run is
inaccurate with probability at most $N_2\eps=1/10$.
\end{enumerate}

By a union bound, with probability at least $7/10$ none of the three bad events occurs. In that
case, $\calD$ is a $\nu$-oracle for $S$, and every estimate of the actual run satisfies
$|\widehat{\Inf}_g-\Inf_{i_g}(f)|\le\delta$. It remains to show that the output is within
$\delta$ of $\MaxInf(f)$.

\emph{The output is at most $\MaxInf(f)+\delta$.} Every estimate is at most
$\Inf_{i_g}(f)+\delta\le\MaxInf(f)+\delta$, and so is $0$.

\emph{The output is at least $\MaxInf(f)-\delta$.} If $\MaxInf(f)<\delta$, this holds because the
output is nonnegative. Otherwise, let $i^*$ be a coordinate with $\Inf_{i^*}(f)=\MaxInf(f)\ge\delta$.
By Lemma~\ref{lem:low-deg} with $c=1-\delta/4$, which applies since
$s/\bigl((\delta/4)\Inf_{i^*}(f)\bigr)\le 4s/\delta^2\le d$,
\[
\Inf_{i^*}^{\le d}(f)\ \ge\ \Bigl(1-\frac\delta4\Bigr)\Inf_{i^*}(f)\ \ge\ \frac34\,\delta\ \ge\ \frac\delta4.
\]
Hence $i^*\in S$, so $i^*=i_g$ for some $g\in\calD$, and the output is at least
$\widehat{\Inf}_g\ge\Inf_{i^*}(f)-\delta=\MaxInf(f)-\delta$.
\end{proof}

\bibliographystyle{plain}
\bibliography{references}

\end{document}